\documentclass[10pt]{article}
\ifdefined\XeTeXversion\else\usepackage[utf8]{inputenc}\fi
\usepackage[T1]{fontenc}
\renewcommand{\baselinestretch}{1.2}
\usepackage{fullpage,lmodern}
\usepackage{amsmath,amsthm,amsfonts,amssymb,mathtools}
\usepackage{microtype,booktabs,array,enumitem,graphicx,url,etoolbox}

\usepackage[numbers]{natbib}
\usepackage[colorlinks=true,linkcolor=black,citecolor=black,urlcolor=black]{hyperref}
\graphicspath{{figures/}}
\allowdisplaybreaks[1]
\theoremstyle{plain}
\newtheorem{theorem}{Theorem}[section]
\newtheorem{proposition}[theorem]{Proposition}
\newtheorem{lemma}[theorem]{Lemma}
\newtheorem{corollary}[theorem]{Corollary}
\theoremstyle{definition}

\newtheorem{remark}[theorem]{Remark}

\newcommand{\Pb}{\mathbb P}
\newcommand{\Eb}{\mathbb E}
\newcommand{\one}{\mathbf 1}
\newcommand{\Pois}{\operatorname{Pois}}
\newcommand{\KL}{\mathrm D}

\title{Bits Through Queues With a Hard Packet Budget}
\author{Songtao Feng\thanks{\small Department of Electronic Engineering and Information Science, University of Science and Technology of China, Hefei 230026, China. E-mail: \texttt{fst@ustc.edu.cn}.}, \quad Chen Gong\thanks{\small Department of Electronic Engineering and Information Science, University of Science and Technology of China, Hefei 230026, China. E-mail: \texttt{cgong821@ustc.edu.cn}.}, \quad Wenyi Zhang\thanks{\small Department of Electronic Engineering and Information Science, University of Science and Technology of China, Hefei 230026, China. E-mail: \texttt{wenyizha@ustc.edu.cn}.}}
\date{}
\hypersetup{
  pdftitle={Bits Through Queues With a Hard Packet Budget},
  bookmarksdepth=3,
  pdfauthor={Songtao Feng, Chen Gong, Wenyi Zhang},
  pdfkeywords={Timing channel, exponential queue, hard packet budget, capacity, information radius, departure feedback, correct decoding exponent, channel dispersion}
}

\begin{document}
\maketitle

\begin{abstract}
Consider a timing channel where a transmitter encodes a message by choosing when to inject at most $N$ identical packets into an exponential queue of rate $\mu$, and the receiver observes only the departure times up to a deadline $T$. We determine the Shannon and R\'enyi information radii for every $T$ and $N$ by matching the departure law at suitable service rates without feedback. For a linear packet budget $N=\lfloor\Gamma T\rfloor$, we derive the error exponent from the critical rate to capacity and the correct decoding exponent above capacity, with or without departure feedback. In particular, we show that although capacity saturates at $\Gamma=\mu/\mathrm{e}$, a larger packet budget can still increase the optimal correct decoding probability by an exponential factor at sufficiently high message rates. Finally, for any growing packet budget, we derive a Gaussian approximation near capacity and quantify moderate deviations above it.

\end{abstract}


\setcounter{tocdepth}{3}
\begingroup
\renewcommand{\baselinestretch}{1.0}\normalsize
\tableofcontents
\endgroup

\section{Introduction}\label{sec:intro}

In Shannon's noiseless telegraph model~\cite{Shannon1948}, a receiver can distinguish a letter space from a word space by the length of the pause. Similarly, a transmitter sending identical packets can encode a message in the gaps between injections. When the packets pass through a queue, the receiver observes only their departure times, and a long gap between departures can reflect a pause at the transmitter, a long service time, or both. Inspired by the observation that timing itself conveys information, Anantharam and Verd\'u~\cite{AV96} first studied the capacity of a single-server timing channel with independent exponential service times of rate $\mu$. They showed that, without an arrival-rate constraint, the capacity is $\mu/\mathrm{e}$ nats per unit time, with or without departure feedback.

Consider the case where a transmitter must convey one of $L\ge2$ messages by time $T$ through an initially empty exponential queue. Suppose that only one packet is available and the transmitter assigns a distinct injection time in $[0,T]$ to each message. The two closest times, say $a<b$, are at most $T/(L-1)$ apart, and a departure between $a$ and $b$ rules out the later injection. Specifically, the probability of no departure by $b$ is $\mathrm{e}^{-\mu(b-a)}$ for the earlier injection and one for the later injection. If no departure has occurred by $b$, waiting longer cannot help the receiver distinguish the two messages. This follows from memorylessness in an exponential queue, where the remaining service time of a packet has the same distribution as the full service time of a fresh packet.

To make the messages easier to distinguish, the transmitter could space the injection times farther apart over a longer interval or, with a second packet, assign a pair of injection times to each message within the original interval. In practice, the number of transmission attempts per message may be limited. For instance, the Constrained Application Protocol (CoAP) allows at most four retransmissions of a confirmable message by default~\cite{BetzlerEtAl2015}. We capture this restriction by imposing a hard packet budget. In particular, the transmitter chooses the injection times freely but may inject at most $N$ packets per message on every realization. We count all injected packets, including those still waiting or in service at $T$.

A fixed observation interval and a fixed number of packets already appear in the window codes of Sundaresan and Verd\'u~\cite{SundaresanVerdu2000}, whose capacity theorem concerns reliable communication as the interval grows. For a linear packet budget $N_T=\lfloor\Gamma T\rfloor$ with $\Gamma>0$, maximizing the classical rate $\lambda\log(\mu/\lambda)$~\cite{AV96} over departure rates $0<\lambda<\mu$ subject to $\lambda\le\Gamma$ gives the optimizer $\lambda^*=\min\{\Gamma,\mu/\mathrm{e}\}$. The maximum rate saturates at $\Gamma=\mu/\mathrm{e}$. When an application fixes $L$ and $T$, the packet budget may be insufficient to meet a reliability target. At a fixed rate above capacity, the error probability tends to one as $T$ grows, yet additional packets can substantially increase the probability of correct decoding. We therefore ask the following question.

\emph{How does the packet budget affect capacity, and how does the optimal correct decoding probability vary with the budget once capacity saturates?}

We answer this question for a first-in-first-out (FIFO) exponential queue with and without departure feedback. In both cases, the capacity is $C(\Gamma)=\lambda^*\log(\mu/\lambda^*)$. We illustrate through the following example how the gain from additional packets depends on the message rate. Let $\mu=1$ and $N_T=\lfloor T/2\rfloor$, so that the budget per unit time approaches $\Gamma=1/2$. The capped and uncapped queues have the same capacity and dispersion, both equal to $1/\mathrm{e}$, and their correct decoding exponents agree from capacity up to the cap activation threshold $r_{\mathrm c}=\log 2$. However, at any fixed rate above $r_{\mathrm c}$, removing the budget increases the optimal correct decoding probability by a factor that grows exponentially~with~$T$~(Fig.~\ref{fig:activation}).

\begin{samepage}
Our main contributions are threefold. 

First, for every deadline $T>0$ and integer packet budget $N\ge0$, we characterize in Theorem~\ref{th:feedback_radii} the exact Shannon ($\alpha=1$) and R\'enyi ($\alpha>1$) information radii
\begin{equation}\label{eq:intro_normalizer}
 K_{\alpha,T,N}=\log\sum_{j=0}^{N}\frac{(\lambda_\alpha T)^j}{j!},\qquad
 \lambda_1=\frac{\mu}{\mathrm{e}},\qquad
 \lambda_\alpha=\mu\alpha^{-\frac{1}{\alpha-1}},\quad\alpha>1,
\end{equation}
\end{samepage}\par
\noindent where departure feedback does not increase either radius. To establish achievability, we draw the number of injections in $(0,T)$ and limit the initial batch to the remaining budget. For Shannon capacity, we induce a Poisson departure process of rate $\mu/\mathrm{e}$ conditioned on at most $N$ points by $T$, while for order-$\alpha$ Sibson capacity, we induce the corresponding law of rate $\lambda_\alpha$ at the auxiliary service rate $\alpha\mu$ to attain the bound at $\mu$. Despite the fact that no input law attains both capacities for finite $N\ge1$, one sequence of input laws can approach both capacities per unit time as $T\to\infty$ for any fixed $\alpha>1$ (Remark~\ref{rem:jointinput}).

Second, we investigate how the packet budget affects decoding. With one packet, equally spaced injection times maximize the probability of correct decoding by $T$ (Proposition~\ref{prop:one_packet}). For a fixed deadline $T$ and packet budget $N$, the optimal correct decoding probability is asymptotic to $\mathrm{e}^{K_{\infty,T,N}}/L$ as $L\to\infty$, where $K_{\infty,T,N}$ is the order-$\infty$ radius (Proposition~\ref{prop:envelope}). For a linear budget $N_T=\lfloor\Gamma T\rfloor$, we determine the correct decoding exponent above capacity (Theorem~\ref{th:channel_exp}). When $\mu/\mathrm{e}<\Gamma<\mu$, this exponent exceeds its uncapped value precisely for rates above $r_{\mathrm c}$. At $r_{\mathrm c}$, the slope is continuous and the second derivative jumps upward (Proposition~\ref{prop:activation}). Below capacity, we vary the auxiliary service rate with the message and past departures to obtain a converse that matches the random coding exponent from the critical rate to capacity (Theorem~\ref{thm:reliability}). Feedback leaves both exponents unchanged in these ranges.

Third, we characterize decoding near capacity for any budget sequence $N_T\to\infty$ (Theorem~\ref{thm:message_gaussian}). For $L_T$ equiprobable messages, the transition occurs around $\log L_T=K_{1,T,N_T}$ on the scale $\sqrt{\kappa_T}$, where $\kappa_T=\min\{N_T,\mu T/\mathrm{e}\}$. The Gaussian converse bounds the joint probability of correct decoding and an atypical departure count uniformly over feedback codes. For moderate deviations above the finite-horizon Shannon capacity, $\kappa_T$ also determines how fast the correct decoding probability decays. In consequence, the relevant scale is $\sqrt{N_T}$ for a growing sublinear budget and $\sqrt{\mu T/\mathrm{e}}$ for a superlinear budget. In the latter case, the loss in optimal correct decoding probability relative to the uncapped queue is $o(\mathrm{e}^{-aT})$ for every $a>0$, uniformly in $L_T$ (Corollary~\ref{cor:superlinear}).

\subsection[Related Work on Timing Channel Capacity]{Related Work on Timing Channel Capacity}
Anantharam and Verd\'u~\cite{AV96} consider a fixed number of packets per codeword in an exponential queue and require the decoder to observe all departures. They bound the time of the last departure averaged over equiprobable messages and service times, and obtain the capacity $\lambda\log(\mu/\lambda)$ at output rate $0<\lambda<\mu$. In the window codes studied by Sundaresan and Verd\'u~\cite{SundaresanVerdu2000}, each codeword specifies $N$ injections before $T$, and the decoder observes only departures through $T$. Wagner and Anantharam~\cite{WagnerAnantharam2005} explained why the converse for codes that require observing all departures does not apply directly to window codes. They also observed that when injections at $T$ are allowed, the transmitter can use any remaining packets at $T$ without changing the observed departures. Therefore, in our model, requiring exactly $N$ injections is equivalent to allowing at most $N$, with or without feedback. In this work, we study how $N$ affects the optimal correct decoding probability for a given deadline $T$ and message count $L$.

Sundaresan and Verd\'u~\cite{SV06} derived the departure likelihood and information density for the uncapped queue. They showed that a geometric initial batch followed by independent Poisson injections of rate $\mu/\mathrm{e}$ achieves the maximum mutual information $\mu T/\mathrm{e}$. Their achievability proof is based on Burke's theorem~\cite{Burke1956} for a stationary $M/M/1$ queue, where departures form a Poisson process at the same rate and the initial batch can exceed any finite budget. In comparison, our model imposes a hard packet budget. In Lemma~\ref{lem:matching}, we couple the initial batch size to the number of later injections to ensure that the total never exceeds $N$ and that the departure process follows the Poisson law conditioned on at most $N$ departures by $T$.

For one packet injected in $[0,T]$ with exponential delay, Rose and Mian~\cite{RoseMian} obtained the maximum mutual information $\log(1+\mu T/\mathrm{e})$ when the eventual departure is observed. Note that, given silence through $T$, the residual delay is independent of the injection time by memorylessness. Hence,~\eqref{eq:intro_normalizer} recovers this value for $N=\alpha=1$ even though our receiver observes departures only through $T$.

In the Poisson channel~\cite{Davis1980,Kabanov1978,Wyner88,Wyner88II}, the transmitter controls the intensity directly, while in the queue it controls only the injection times. In particular, given the injection and departure histories, the departure intensity is $\mu$ while the server is busy and zero otherwise. Leveraging Sibson's definition of R\'enyi information~\cite{Sibson1969}, Nakibo\u{g}lu~\cite{Nakiboglu2019} showed that the order-$\alpha$ R\'enyi capacity of the family of Poisson processes with deterministic intensities in $[0,\mu]$ is $\lambda_\alpha T$, a value we recover from~\eqref{eq:intro_normalizer} by letting $N\to\infty$ for fixed $T$.

\subsection[Related Work on Decoding in Timing Channels]{Related Work on Decoding in Timing Channels}
For the exponential timing channel without feedback, Ar\i kan~\cite{Arikan02} obtained matching error-exponent bounds from the critical rate to capacity. Wagner and Anantharam~\cite{WagnerAnantharam2005} then supplied the window-code converse needed in the sphere-packing argument and determined the zero-rate error exponent. Above capacity, Wagner and Anantharam~\cite{WA04} obtained the correct decoding exponent of the uncapped queue with and without feedback. In our work, we determine how many packets per unit time are needed to attain this exponent at a given message rate. Note that our feedback results rely on exponential service, since departure feedback can increase capacity for some other service time distributions~\cite{AptelTchamkerten2020,SahasranandTchamkerten2024}.

The Gaussian limit describes coding at finite blocklengths near capacity~\cite{PPV10}. Riedl et al.~\cite{Riedl} derived an achievable rate bound for a discrete-time queue with memoryless service, while Yang et al.~\cite{YangEtAl2018} determined the dispersion of the additive exponential-noise channel under a sum constraint on the inputs. Note that the decoder in the latter model observes all $n$ outputs, whereas in our model the number of departures by~$T$ can be random even when exactly $N$ packets are injected.

Under peak and average power constraints, Sakai et al.~\cite{SakaiTanKovacevic2020} established the second-order term for the continuous-time Poisson channel. We show in Remark~\ref{rem:poisson_dispersion} that the Poisson channel with an average intensity constraint and the queue with a hard packet budget can have the same capacity but different dispersions. For memoryless classical--quantum channels with positive maximum dispersion $V_{\max}$, Chubb et al.~\cite{ChubbTanTomamichel2017} obtained the moderate-deviations constant $1/(2V_{\max})$ above capacity.

The rest of this paper is organized as follows. Section~\ref{sec:model} introduces the system model. Section~\ref{sec:queue} establishes the exact Shannon and R\'enyi information radii for a given deadline and packet budget. In Section~\ref{sec:finite}, we provide finite-horizon bounds on the optimal correct decoding probability. Section~\ref{sec:exponents} determines the capacity and decoding exponents, and Section~\ref{sec:gaussian} studies decoding near capacity. Finally, Section~\ref{sec:conclusion} concludes the paper.

\emph{Notation.} All logarithms are natural, and information is measured in nats. We write $[x]_+=\max\{x,0\}$ and use $\one\{\mathcal A\}$ for the indicator of an event $\mathcal A$. We use $\Pb\{\cdot\}$ and $\Eb[\cdot]$ for the probability and expectation operators, respectively. For two distributions $P$ and $Q$ on the same measurable space, we write $\KL(P\Vert Q)$ for the relative entropy of $P$ with respect to $Q$. For a channel with input $U$ and output $Y$, we use $\mathrm{I}(U;Y)$ to denote their mutual information. We also use the standard Landau symbols $O(\cdot)$ and $o(\cdot)$. Specifically, for $g_T>0$, $f_T=O(g_T)$ means that $f_T/g_T$ remains bounded, and $f_T=o(g_T)$ means that $f_T/g_T\to0$. We write $f_T\sim g_T$ if $f_T/g_T\to1$. The standard normal distribution function is denoted as $\Phi$.

\section{System Model}\label{sec:model}
\subsection{Queue and Packet Budget}\label{sec:timing-model}
Consider a transmitter sending identical packets through an initially empty single-server first-in-first-out (FIFO) queue. By the decoding deadline $T>0$, the transmitter can inject at most $N$ packets, where $N\ge0$ is an integer. Let $A=(a_1,\ldots,a_n)$ denote the sequence of injection times in $[0,T]$, with $0\le n\le N$ on every realization. Arrange the injection times in nondecreasing order and break ties according to the service order. Let $A(t)$ denote the number of packets injected by time $t$, including those injected at time zero.

Packet $i$ enters service as soon as it has been injected and all previous packets have departed. The service times $X_i$ are independent and identically distributed (i.i.d.) with $X_i\sim\operatorname{Exp}(\mu)$, where $\mu>0$ is the service rate. Therefore, the departure time $Y_i$ of packet $i$ satisfies
\begin{equation}\label{eq:fifo}
 Y_i=\max\{a_i,Y_{i-1}\}+X_i,\qquad 1\le i\le n,\qquad Y_0=0.
\end{equation}
This recursion holds with or without departure feedback. Let $M$ denote the number of departures by $T$. The receiver observes only the sequence of departure times $Y=Y_{[0,T]}=(Y_1,\ldots,Y_M)$, which is empty if $M=0$. Note that in the absence of a departure, the receiver cannot tell from $Y$ alone whether the queue is empty or the first packet is still in service at the deadline $T$.

Without feedback, the transmitter chooses the entire schedule $A$ before transmission. If instantaneous departure feedback is allowed, it observes any departure at $t$ before deciding how many packets to inject at $t$. A deterministic policy $\pi$ is a measurable rule specifying injections for every finite departure history. If two histories agree through $t$, the injections prescribed through $t$ must also agree. The transmitter has no advance knowledge of the service times and cannot withdraw a packet or change its service rate. Let $A^\pi(t)$ count the injections through $t$ under policy $\pi$. Under the hard packet budget constraint, we require $A^\pi(T)\le N$ on every realization at each service rate under consideration. This allows us to evaluate the same policy at different service rates without violating the budget. In the uncapped queue, the number of injections by $T$ must be finite almost surely at the actual service rate $\mu$. In either model, $A^\pi(T)$ counts every injected packet, no matter whether it has departed, is in service, or is still waiting at $T$. We assume that the buffer has no separate size constraint and that no packets are lost in the queue.

The packet budget, which limits the average injection rate over $[0,T]$ to $N/T$, imposes no minimum spacing between injections. The transmitter may, for example, inject all $N$ packets at time zero. As $T\to\infty$, we study the correct decoding probability under three budget regimes. A budget is linear if $N_T/T\to\Gamma\in(0,\infty)$. The budget is sublinear if $N_T/T\to0$ and superlinear if $N_T/T\to\infty$.

\subsection{Codes and Success Probability}
Suppose that a message $J$ is drawn from the set $\{1,\ldots,L\}$, where $L\ge1$ is an integer. Given $J$, the encoder selects an injection schedule without feedback or a causal injection policy with feedback. The receiver then estimates $J$ from the departure sequence $Y$. Let $\widehat J$ denote its estimate. To allow for randomized encoding and decoding, we give the encoder and decoder one shared random seed and one private seed each. The message, the service sequence, and the three seeds are mutually independent. For fixed seeds, each message determines a policy, and $\widehat J$ is then a function of $Y$ alone. Averaging over the seeds will extend any uniform upper bound for deterministic codes to randomized codes.

For the decoding problem, we assume that the $L$ messages are equiprobable. Our objective is to maximize the correct decoding probability $P_{\mathrm{c}}=\Pb\{\widehat J=J\}$. For the cases without and with departure feedback, respectively, we define
\begin{align}
 &P_{\mathrm{c},\mathrm{nf}}^*(L,T,N)=\sup_{\text{no-feedback codes}}P_{\mathrm{c}},\label{eq:pc_definition}\\
 &P_{\mathrm{c},\mathrm{fb}}^*(L,T,N)=\sup_{\text{feedback codes}}P_{\mathrm{c}}.\notag
\end{align}
Let $P_{\mathrm e}^*=1-P_{\mathrm c}^*$ be the infimum of the error probability over codes. We omit the arguments $L$, $T$, and $N$ when they are clear from the text and drop the subscripts $\mathrm{nf}$ and $\mathrm{fb}$ when a statement applies to coding with and without feedback. For example, $P_{\mathrm{c}}^*(1,T,N)=1$ and $P_{\mathrm{c}}^*(L,T,0)=1/L$.

For $L_T$ messages and a deadline $T$, the message rate is defined as $R_T=(\log L_T)/T$. For either class of codes, the capacity under a budget sequence $N_T$ is the supremum of rates $r$ achievable with vanishing error probability, i.e., $R_T\to r$ and $P_{\mathrm{c}}\to1$ for some sequence of codes as $T\to\infty$. We define the correct decoding exponent as the limit of $-(\log P_{\mathrm{c}}^*)/T$ if it exists. We also call this quantity the strong-converse exponent above capacity. Similarly, below capacity, the error exponent is the limit of $-(\log P_{\mathrm e}^*)/T$ if it exists. At capacity, a zero correct decoding exponent does not determine the limiting value of $P_{\mathrm{c}}^*$, and hence we study this probability near capacity in Section~\ref{sec:gaussian}.

\filbreak
\section{Exact Information Radii}\label{sec:queue}
For a given deadline $T$ and packet budget $N$, we first derive upper bounds on the Shannon and Sibson information with feedback. We then show how the transmitter can achieve each bound without feedback by inducing the required departure distribution.

\subsection{Information Upper Bounds}\label{sec:information_bound}
Before transmission, the encoder draws a policy index $U\sim P$ independently of the service times. The index can include the message and the encoder's private and shared seeds. We use $\pi$ for both a value of $U$ and the deterministic injection policy it specifies. The injection decisions are jointly measurable in $\pi$ and the departure history. For each policy $\pi$, let $W_v^\pi$ denote the distribution of $Y$ at service rate $v>0$ and let $PW_v=\int W_v^\pi\,P(\mathrm{d}\pi)$ denote the output distribution. Without feedback, $\pi$ fixes the schedule in advance. With feedback, the service rate can affect subsequent injections through the observed departures.

Let $\xi$ assign unit mass to the empty departure sequence and Lebesgue measure to each region $0<y_1<\cdots<y_m\le T$, $1\le m\le N$. Denote the densities of $W_v^\pi$ and $PW_v$ with respect to $\xi$ by $w_v^\pi$ and $p_v$, respectively. We omit the superscript $\pi$ when the policy is clear from the text. A departure sequence $y$ is feasible if the queue is nonempty immediately before each departure. Let $M(y)$ denote the number of departures in $y$ and $B_t^\pi(y)$ the busy time through $t$, including the elapsed service of any packet still in service. Set $B_t^\pi(y)=0$ if the sequence through $t$ is infeasible. Write $M=M(Y)$ and $B_t^\pi=B_t^\pi(Y)$, and let $S_v^\pi=M-vB_T^\pi$ denote the compensated departure count. The departure likelihood~\cite{ABGK1993} and the first two moments of $S_v^\pi$ satisfy
\begin{align}
 w_v^\pi(y)&=v^{M(y)}\mathrm{e}^{-vB_T^\pi(y)}\one\{y\text{ feasible}\},\label{eq:likelihood}\\
 \Eb_v S_v^\pi&=0,\qquad \Eb_v\left[\left(S_v^\pi\right)^2\right]=\Eb_v M\le\min\{N,vT\},\label{eq:martingale}
\end{align}
where $\Eb_v$ denotes expectation under $W_v^\pi$. The likelihood in~\eqref{eq:likelihood} is zero for an infeasible sequence. Now fix a feasible departure sequence $y$. Given the first $i-1$ departures, packet $i$ starts service immediately if it is waiting and otherwise at the next injection prescribed by $\pi$, if any. Each completed service of duration $b$ contributes $v\mathrm{e}^{-vb}$. For a packet still in service at $T$, the elapsed service time $b$ contributes the survival factor $\mathrm{e}^{-vb}$. Multiplying these factors yields $v^{M(y)}\mathrm{e}^{-vB_T^\pi(y)}$ since the elapsed service times sum to $B_T^\pi(y)$. For fixed $\pi$ and $y$, neither feasibility nor $B_T^\pi(y)$ depends on $v$.

To compute the moments of $S_v^\pi$, let $w=w_v^\pi(y)$ and $S=S_v^\pi(y)$. For $w>0$,~\eqref{eq:likelihood} gives $\mathrm{d}\log w/\mathrm{d}\log v=S$. Hence, $v\,\mathrm{d}w/\mathrm{d}v=Sw$ and $v^2\,\mathrm{d}^2w/\mathrm{d}v^2=(S^2-M)w$, which also hold for $w=0$. Since $M\le N$, $B_T^\pi\le T$, and $\xi$ has finite mass, we can differentiate $\int w\,\mathrm{d}\xi=1$ twice under the integral on compact subintervals of $v>0$. This gives $\Eb_v M=v\Eb_v B_T^\pi$ and $\Eb_v[(S_v^\pi)^2]=\Eb_v M$, proving~\eqref{eq:martingale}.

Since at most $N$ packets can depart by $T$, consider a Poisson process of rate $\lambda>0$ on $[0,T]$ conditioned on having at most $N$ points. Denote this reference distribution by $Q_{\lambda,T,N}$. Let $\mathcal Z_N(z)=\sum_{j=0}^N z^j/j!$ and $\mathcal Z_\infty(z)=\mathrm{e}^z$. Dividing the Poisson density $\mathrm{e}^{-\lambda T}\lambda^{M(y)}$ by the conditioning probability $\mathrm{e}^{-\lambda T}\mathcal Z_N(\lambda T)$, we obtain the density
\begin{equation}\label{eq:reference}
 q_{\lambda,T,N}(y)=\frac{\lambda^{M(y)}}{\mathcal Z_N(\lambda T)}.
\end{equation}
As in~\eqref{eq:intro_normalizer}, let $\lambda_1=\mu/\mathrm{e}$ and $\lambda_\alpha=\mu\alpha^{-1/(\alpha-1)}$ for $\alpha>1$. For ease of exposition, we write $Q_\alpha=Q_{\lambda_\alpha,T,N}$, denote its density by $q_\alpha$, and let $K_\alpha=K_{\alpha,T,N}=\log\mathcal Z_N(\lambda_\alpha T)$.

\emph{Shannon Information.} By~\eqref{eq:likelihood} and~\eqref{eq:reference}, each departure contributes $\log(\mu/\lambda)$ to the log likelihood ratio at $v=\mu$. For $\lambda=\lambda_1=\mu/\mathrm{e}$, this contribution is one. Hence, for a feasible departure sequence $Y$,
\begin{equation}\label{eq:row_score}
 \log\frac{w_\mu^\pi(Y)}{q_1(Y)}=K_1+S_\mu^\pi,
\end{equation}
where the mean of the log likelihood ratio under $W_\mu^\pi$ is $\KL(W_\mu^\pi\Vert Q_1)=K_1$ since $\Eb_\mu S_\mu^\pi=0$ by~\eqref{eq:martingale}. Considering the joint law of $U$ and $Y$, we have $p_\mu(Y)>0$ almost surely. Therefore, factoring $w_\mu^\pi/q_1=(w_\mu^\pi/p_\mu)(p_\mu/q_1)$ and averaging the logarithm gives
\begin{equation}\label{eq:radii_shannon_chain}
 K_1=\int\KL(W_\mu^\pi\Vert Q_1)\,P(\mathrm{d}\pi)=\mathrm{I}(U;Y)+\KL(PW_\mu\Vert Q_1).
\end{equation}
By the nonnegativity of relative entropy, we have
\begin{equation}\label{eq:shannon_deficit}
 \mathrm{I}(U;Y)=K_1-\KL(PW_\mu\Vert Q_1)\le K_1,
\end{equation}
where equality holds if and only if $PW_\mu=Q_1$.

\emph{R\'enyi Information.} We first give the definition of R\'enyi divergence. Let $f$ and $g$ denote the densities of $F$ and $G$ with respect to a common measure $\zeta$. For $\beta>0$, $\beta\ne1$, the R\'enyi divergence is $\KL_\beta(F\Vert G)=[1/(\beta-1)]\log\int f^\beta g^{1-\beta}\,\mathrm{d}\zeta$, with zero integrand wherever $f=0$. For $\beta>1$, the divergence is infinite if some event has positive probability under $F$ and zero probability under $G$. For $\alpha>1$, the integrand defining $\KL_\alpha(W_\mu^\pi\Vert Q_\alpha)$ contains the factor $\mathrm{e}^{-\alpha\mu B_T^\pi(y)}$ by~\eqref{eq:likelihood}. To recover the likelihood at service rate $\alpha\mu$, we choose $\lambda_\alpha$ so that $\mu^\alpha\lambda_\alpha^{1-\alpha}=\alpha\mu$. We have
\begin{align}
 \left(w_\mu^\pi(y)\right)^\alpha \left(\vphantom{w_\mu^\pi}q_\alpha(y)\right)^{1-\alpha}
 &=\mathcal Z_N(\lambda_\alpha T)^{\alpha-1}
   \left(\mu^\alpha\lambda_\alpha^{1-\alpha}\right)^{M(y)}
   \mathrm{e}^{-\alpha\mu B_T^\pi(y)}\one\{y\text{ feasible}\}\notag\\
 &=\mathrm{e}^{(\alpha-1)K_\alpha}w_{\alpha\mu}^\pi(y).
 \label{eq:renyi_identity}
\end{align}
Since feasibility is independent of the service rate, integrating~\eqref{eq:renyi_identity} gives
\begin{equation}\label{eq:radii_row_moment}
 \int\left(w_\mu^\pi\right)^\alpha q_\alpha^{1-\alpha}\,\mathrm{d}\xi
 =\mathrm{e}^{(\alpha-1)K_\alpha}\int w_{\alpha\mu}^\pi\,\mathrm{d}\xi
 =\mathrm{e}^{(\alpha-1)K_\alpha}.
\end{equation}
Therefore, we have $\KL_\alpha(W_\mu^\pi\Vert Q_\alpha)=K_\alpha$ for every $\pi$.

Let $P_U=P$ and $P_{U,Y}(\mathrm{d}\pi,\mathrm{d}y)=P(\mathrm{d}\pi)\,W_\mu^\pi(\mathrm{d}y)$. The Sibson information $\mathrm{I}_\alpha^{\mathrm{S}}(U;Y)$ is the infimum of $\KL_\alpha(P_{U,Y}\Vert P_UQ_Y)$ over all output distributions $Q_Y$~\cite{Nakiboglu2019,Sibson1969}. To derive the analogue of~\eqref{eq:shannon_deficit}, we average $(w_\mu^\pi(y))^\alpha$ over $P$, use~\eqref{eq:renyi_identity}, and minimize over $Q_Y$ as in Appendix~\ref{app:sibson}, which gives
\begin{equation}\label{eq:renyi_deficit}
 \mathrm{I}_\alpha^{\mathrm{S}}(U;Y)=K_\alpha-
 \KL_{1/\alpha}(PW_{\alpha\mu}\Vert Q_\alpha)\le K_\alpha.
\end{equation}
Note that the information measures in~\eqref{eq:shannon_deficit} and~\eqref{eq:renyi_deficit} are both evaluated at $\mu$. Equality holds in~\eqref{eq:shannon_deficit} precisely when $PW_\mu=Q_1$ and in~\eqref{eq:renyi_deficit} precisely when $PW_{\alpha\mu}=Q_\alpha$ at the auxiliary service rate $\alpha\mu$.

To summarize, for $1\le\alpha<\infty$, we have $\KL_\alpha(W_\mu^\pi\Vert Q_\alpha)=K_\alpha$ for every policy $\pi$. In particular, $\KL_1$ is the relative entropy $\KL$. For either class of policies, the order-$\alpha$ information radius is $\inf_Q\sup_\pi \KL_\alpha(W_\mu^\pi\Vert Q)$, and the upper bound $K_\alpha$ follows by taking $Q=Q_\alpha$.

\subsection{Cap-Preserving Output Matching}\label{sec:matching}
Conditioning the stationary input on the cap biases the number of later arrivals, since each leaves less room for the initial batch. We draw this count from the truncated Poisson law and cap the geometric batch at the remaining budget. Time reversal~\cite{Reich1957} then yields $Q_{\lambda,T,N}$ exactly without feedback.

\allowbreak\begin{samepage}\begin{lemma}[Injection Schedule Construction]
Fix $T>0$, an integer $N\ge0$, and $0<\lambda<v$. The following schedule $A$ induces $Q_{\lambda,T,N}$ at service rate $v$ without feedback and uses at most $N$ packets.\label{lem:matching} Let $\Xi$ count the injections in $(0,T)$ and set $\rho=\lambda/v$. Draw $\Xi$ and $G_0$ independently according to
\begin{equation}\label{eq:matcher_sampler}
 \Pb\{\Xi=j\}=\frac{(\lambda T)^j}{j!\mathcal Z_N(\lambda T)},\quad 0\le j\le N,
 \qquad \Pb\{G_0=g\}=(1-\rho)\rho^g,\quad g=0,1,\ldots,
\end{equation}
where $\Xi$ follows the $\Pois(\lambda T)$ law truncated at $N$ and $G_0\sim\operatorname{Geom}(1-\rho)$. Given $\Xi=j$, inject $\min\{G_0,N-j\}$ packets at time zero. Independently of $G_0$, draw $j$ i.i.d.\ uniform times in $(0,T)$ and inject one packet at each. Here, all the draws above are independent of the service times.
\end{lemma}\end{samepage}

\begin{proof}
In the original timing channel construction, Anantharam and Verd\'u~\cite[Theorem~6]{AV96} apply Burke's theorem~\cite{Burke1956} to a stationary $M/M/1$ queue, and in the fixed-deadline model Sundaresan and Verd\'u~\cite[Proposition~2]{SV06} use a geometric initial batch $G_0$ followed by Poisson injections. We adapt their achievability arguments to satisfy the hard packet budget. In particular, we draw $\Xi$ and $G_0$ independently as in~\eqref{eq:matcher_sampler} and set $G=\min\{G_0,N-\Xi\}$. The transmitter schedules all $G+\Xi\le N$ injections in advance, i.e., without feedback. We will verify that time reversal preserves the resulting path density.

\emph{Step 1. Path density.} Given $\Xi=j\ge1$, the ordered injection times have joint density $j!/T^j$ on $0<s_1<\cdots<s_j<T$, where $s_i$ denotes the $i$th injection time in $(0,T)$. Multiplying by the count probability in~\eqref{eq:matcher_sampler} gives
\begin{equation}\label{eq:matcher_arrival_density}
 \Pb\{\Xi=j\}\frac{j!}{T^j}=\frac{\lambda^j}{\mathcal Z_N(\lambda T)},\qquad 0\le j\le N.
\end{equation}
This is exactly the density of $Q_{\lambda,T,N}$ in~\eqref{eq:reference}, including the mass of the empty sequence for $j=0$. Given $\Xi=j$, the initial batch size $G$ is independent of the $j$ injection times. Capping $G_0$ at $N-j$ assigns the tail probability $\Pb\{G_0\ge N-j\}=\rho^{N-j}$ to $G=N-j$. Thus, for any integer $g$,
\begin{equation}\label{eq:matcher_initial_batch}
 \Pb\{G=g\mid\Xi=j\}=
 \begin{cases}
  (1-\rho)\rho^g, & 0\le g<N-j,\\
  \rho^{N-j},     & g=N-j,\\
  0,              & \text{otherwise}.
 \end{cases}
\end{equation}
Let $G'$ denote the queue length at $T$. Since $M$ packets depart by $T$, we have
\begin{equation}\label{eq:matcher_conservation}
 G+\Xi=G'+M\le N.
\end{equation}
Let a path $\omega$ record the initial queue length $G$ and the ordered event times in $(0,T)$, each marked as an arrival or a departure. Given the schedule, the departure density on a feasible path with busy time $B$ is $v^M\mathrm{e}^{-vB}$ by~\eqref{eq:likelihood}. Combining this density with~\eqref{eq:matcher_arrival_density} and~\eqref{eq:matcher_initial_batch} gives the density of the path $\omega$
\begin{equation}\label{eq:matcher_path_density}
 p(\omega)=\frac{\rho^G\lambda^\Xi v^M\mathrm{e}^{-vB}}{\mathcal Z_N(\lambda T)}
 \times\begin{cases}
  1-\rho, & G+\Xi<N,\\
  1,      & G+\Xi=N.
 \end{cases}
\end{equation}

\begin{figure}[!htbp]
\centering
\includegraphics[width=0.98\linewidth]{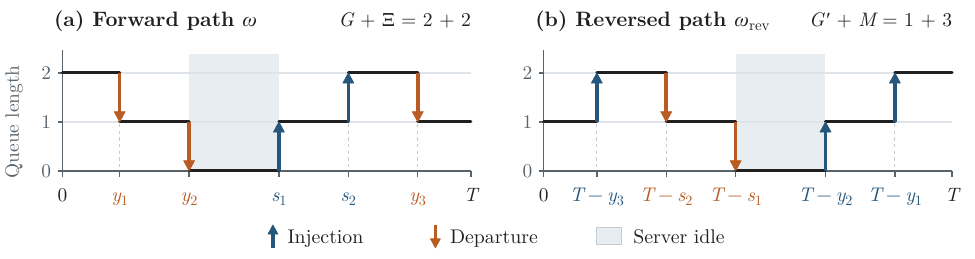}
\caption[Time reversal of a queue path]{An example of time reversal for $N=4$. An injection at $s_i$ becomes a departure at $T-s_i$, and a departure at $y_i$ becomes an injection at $T-y_i$. Both paths have busy time $B$ and satisfy $G+\Xi=G'+M=4$.}\label{fig:queue_reversal}
\end{figure}

\emph{Step 2. Departure law.} To reverse $\omega$ as in Fig.~\ref{fig:queue_reversal}, start with $G'$ packets and replace each arrival at $t$ by a departure at $T-t$ and vice versa. Let $\mathbf t=(t_1,\ldots,t_k)$ denote the ordered times of the $k=\Xi+M$ events. The reversed event times are $\mathbf t_{\mathrm{rev}}=(T-t_k,\ldots,T-t_1)$. The queue visits the same states for the same durations in reverse order. Hence, the reversed path $\omega_{\mathrm{rev}}$ is feasible, ends with $G$ packets, and has the same busy time~$B$.

\begin{samepage}
\noindent The reversed path has $M$ arrivals and $\Xi$ departures, so a change of variables in~\eqref{eq:matcher_path_density} gives
\begin{equation}\label{eq:matcher_reversed_path}
 p(\omega_{\mathrm{rev}})\,\mathrm{d}\mathbf t_{\mathrm{rev}}=
 \frac{\rho^{G'}\lambda^M v^\Xi\mathrm{e}^{-vB}}{\mathcal Z_N(\lambda T)}
 \left|\det\frac{\partial\mathbf t_{\mathrm{rev}}}{\partial\mathbf t}\right|\,\mathrm{d}\mathbf t
 \times\begin{cases}
  1-\rho, & G'+M<N,\\
  1,      & G'+M=N.
 \end{cases}
\end{equation}
Since the $i$th reversed event time is $T-t_{k+1-i}$, the Jacobian matrix has $-1$ on the antidiagonal and zeros elsewhere, and its determinant thus has absolute value one. Note also that the path is unchanged for $k=0$. By~\eqref{eq:matcher_conservation}, the same case applies to both paths. Combining~\eqref{eq:matcher_path_density} and~\eqref{eq:matcher_reversed_path}, and using $\rho=\lambda/v$, we have
\begin{equation}\label{eq:matcher_reversal_ratio}
 \frac{p(\omega_{\mathrm{rev}})}{p(\omega)}=\rho^{G'-G}\left(\frac{\lambda}{v}\right)^{M-\Xi}=\rho^{G'+M-G-\Xi}=1.
\end{equation}
\end{samepage}

\noindent By~\eqref{eq:matcher_reversed_path} and~\eqref{eq:matcher_reversal_ratio}, integrating $p$ over a measurable set of paths or over its reversal gives the same probability. Therefore, $Y$ has the law of the reflected injection times in $(0,T)$. Reflection preserves their count $m$ and conditional density $m!/T^m$. For $m=M(y)$,~\eqref{eq:matcher_arrival_density} gives
\begin{equation}\label{eq:matcher_output_law}
 p_v(y)=\Pb\{M=m\}\frac{m!}{T^m}
 =\Pb\{\Xi=m\}\frac{m!}{T^m}
 =\frac{\lambda^m}{\mathcal Z_N(\lambda T)}=q_{\lambda,T,N}(y),\qquad 0\le m\le N.
\end{equation}
This concludes the proof that $Y\sim Q_{\lambda,T,N}$.
\end{proof}

\subsection{Exact Capped Radii}\label{sec:radii}
The construction in Lemma~\ref{lem:matching} attains each bound in Section~\ref{sec:information_bound} without feedback. For capacities evaluated at $\mu$, we match $Q_1$ at $\mu$ in the Shannon case and $Q_\alpha$ at $\alpha\mu$ in the Sibson case.
\begin{theorem}[Exact Finite-Horizon Radii]\label{th:feedback_radii}
For any deadline $T>0$, integer packet budget $N\ge0$, and $1<\alpha<\infty$, the Shannon and Sibson capacities are equal to the corresponding information radii, i.e.,
\begin{equation}\label{eq:radii}
\sup_P \mathrm{I}(U;Y)=K_{1,T,N}=\log \mathcal Z_N\left(\frac{\mu T}{\mathrm{e}}\right),\qquad
\sup_P \mathrm{I}_\alpha^{\mathrm{S}}(U;Y)=K_{\alpha,T,N}=\log \mathcal Z_N(\lambda_\alpha T),
\end{equation}
where the suprema range over all input distributions $P$ and jointly measurable families of admissible policies. The unique minimizing output distributions are $Q_1$ and $Q_\alpha$, respectively. Both identities hold with and without feedback. In particular, the transmitter can attain either supremum in the no-feedback scenario by drawing the entire injection schedule in advance.
\end{theorem}
\begin{proof}
\setlength{\abovedisplayskip}{5pt plus 1pt minus 2pt}\setlength{\belowdisplayskip}{5pt plus 1pt minus 2pt}For each order $\alpha\in[1,\infty)$, we first show that a no-feedback input attains the upper bound, then prove a matching lower bound on the radius, and finally identify the unique minimizing output law.\par \emph{Shannon information.} Let $P_1^*$ be the schedule distribution in Lemma~\ref{lem:matching} for $(v,\lambda)=(\mu,\mu/\mathrm{e})$. Then $P_1^*W_\mu=Q_1$, so $\mathrm{I}(U;Y)=K_1$ by~\eqref{eq:shannon_deficit}. For any output law $Q'$, averaging over $P_1^*$ and applying the chain rule for relative entropy as in~\eqref{eq:radii_shannon_chain} gives
\begin{align}
 \sup_\pi\KL(W_\mu^\pi\Vert Q')
 &\ge\int\KL(W_\mu^\pi\Vert Q')\,P_1^*(\mathrm{d}\pi)\notag\\
 &=K_1+\KL(Q_1\Vert Q')\ge K_1.
 \label{eq:radii_shannon_center}
\end{align}
The equality in~\eqref{eq:radii_shannon_center} holds even if $\KL(Q_1\Vert Q')=\infty$. The last inequality is tight only for $Q'=Q_1$.

\emph{R\'enyi information.} For $\alpha>1$, choose $P_\alpha^*$ in Lemma~\ref{lem:matching} with $(v,\lambda)=(\alpha\mu,\lambda_\alpha)$. Then $P_\alpha^*W_{\alpha\mu}=Q_\alpha$, so that $\mathrm{I}_\alpha^{\mathrm{S}}(U;Y)=K_\alpha$ at the actual service rate $\mu$ by~\eqref{eq:renyi_deficit}, even though $P_\alpha^*W_\mu$ need not equal $Q_\alpha$. Averaging~\eqref{eq:renyi_identity} over $P_\alpha^*$ gives
\begin{align}
 \int\left(w_\mu^\pi\right)^\alpha\,P_\alpha^*(\mathrm{d}\pi)
 &=\mathrm{e}^{(\alpha-1)K_\alpha}q_\alpha^{\alpha-1}
   \int w_{\alpha\mu}^\pi\,P_\alpha^*(\mathrm{d}\pi)\notag\\
 &=\mathrm{e}^{(\alpha-1)K_\alpha}q_\alpha^\alpha.
 \label{eq:renyi_attaining_density}
\end{align}
Averaging the exponentiated divergences over $P_\alpha^*$ and using~\eqref{eq:renyi_attaining_density} in~\eqref{eq:radii_sibson_decomposition} of Appendix~\ref{app:sibson}, we obtain
\begin{align}
 \sup_\pi\KL_\alpha(W_\mu^\pi\Vert Q')
 &\ge \frac{1}{\alpha-1}\log\int\exp\!\left\{(\alpha-1)\KL_\alpha(W_\mu^\pi\Vert Q')\right\}P_\alpha^*(\mathrm{d}\pi)\notag\\
 &=K_\alpha+\KL_\alpha(Q_\alpha\Vert Q')\ge K_\alpha.
 \label{eq:radii_renyi_center}
\end{align}
Equality in the last inequality requires $Q'=Q_\alpha$, proving uniqueness.
\end{proof}

\begin{samepage}\begin{remark}[Dependence of the Optimal Input on the Order]
Fix $\alpha>1$. Although output matching requires distinct inputs for $N\ge1$, one sequence of input laws can be asymptotically optimal at both orders.\label{rem:jointinput}
\begin{enumerate}[label=\arabic*),leftmargin=*,nosep]
\item For $T>0$ and finite $N\ge1$, each output-matching condition fixes the probability of injecting at least one packet at time zero. This probability is strictly higher for Shannon capacity than for order-$\alpha$ Sibson capacity, so no input distribution achieves both capacities.
\item For any budget sequence, the transmitter can approach both capacities per unit time as $T\to\infty$ by choosing $P_\alpha^*$ with probability $1/(1+\mu T)$ and $P_1^*$ otherwise.
\end{enumerate}
\noindent Appendix~\ref{app:jointinput} gives the proof.
\end{remark}\end{samepage}

For a fixed deadline $T$ and packet budget $N$, the order-$\infty$ radius determines the gain over guessing as the number of messages grows. Let $\KL_\infty(F\Vert G)$ denote the logarithm of the least upper bound on $\mathrm{d}F/\mathrm{d}G$ that holds with probability one under $G$. The divergence is infinite if no finite bound exists or $F$ is not absolutely continuous with respect to $G$. With $\lambda_\infty=\mu$, we define the order-$\infty$ information radius by
\begin{equation}\label{eq:infty_radius}
 K_{\infty,T,N}\coloneqq\inf_Q\sup_\pi\KL_\infty(W_\mu^\pi\Vert Q)
 =\log\mathcal Z_N(\mu T).
\end{equation}
In fact, the likelihood ratio relative to $Q_{\mu,T,N}$ is at most $\mathcal Z_N(\mu T)$ by~\eqref{eq:likelihood}. Conversely, by monotonicity of R\'enyi divergence, the radius is at least $K_{\alpha,T,N}$ for each finite $\alpha>1$. Letting $\alpha\to\infty$ gives~\eqref{eq:infty_radius} since $\lambda_\alpha\uparrow\mu$.

\begin{figure}[!htbp]
\centering\includegraphics[width=0.88\linewidth]{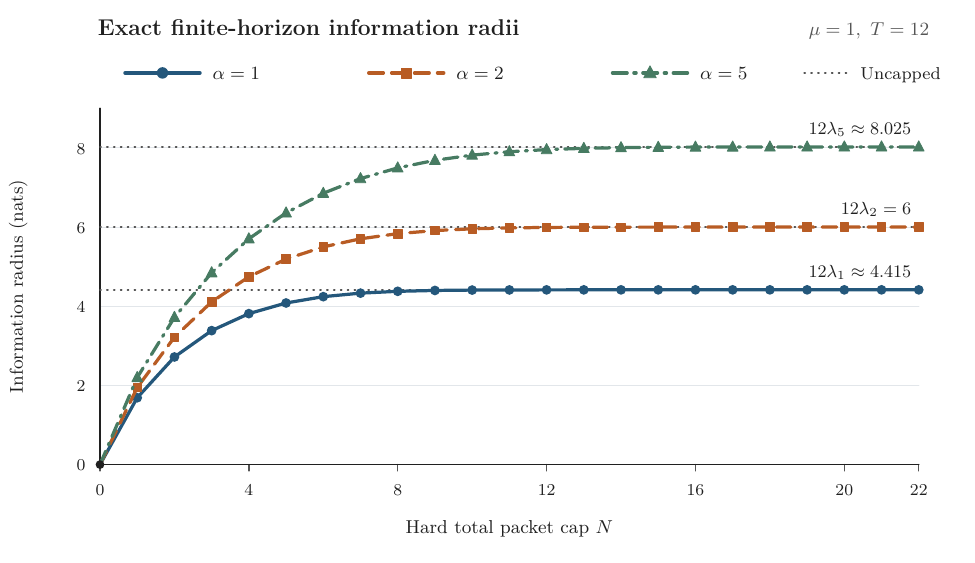}
\caption{Information radii versus the packet budget $N$ for $\mu=1$ and $T=12$. The markers give the radii at integer budgets, and the thin dotted lines indicate the uncapped values $\lambda_\alpha T$.}\label{fig:finite_radii}
\end{figure}

For fixed $T$, each additional packet contributes a positive term to the sum in~\eqref{eq:radii} and~\eqref{eq:infty_radius}. Thus, $K_{\alpha,T,N}$ increases strictly with $N$ and converges to $\lambda_\alpha T$ as $N\to\infty$ (Fig.~\ref{fig:finite_radii}).

\subsection{Uncapped Radii}\label{sec:uncapped}
For the uncapped queue ($N=\infty$) with a fixed deadline $T>0$, the number of injections is finite almost surely at rate $\mu$. With feedback, this number can change with the service rate. Appendix~\ref{app:uncapped-proof} shows that it remains finite almost surely at each fixed auxiliary rate and proves the following identities. We extend $\xi$ to all finite departure sequences and let $Q_{\lambda,T,\infty}$ be the unconditioned Poisson law with density $q_{\lambda,T,\infty}(y)=\mathrm{e}^{-\lambda T}\lambda^{M(y)}$. A sequence is feasible if the policy makes finitely many injections along this sequence and the queue is nonempty immediately before each departure. \mbox{For any feasible sequence $y$, we have}
\begin{align}
 &\log\frac{w_\mu^\pi(y)}{q_{\mu/\mathrm{e},T,\infty}(y)}
 =\frac{\mu T}{\mathrm{e}}+M(y)-\mu B_T^\pi(y),
 \label{eq:uncapped_shannon_identity}\\
 &\left(w_\mu^\pi(y)\right)^\alpha\left(q_{\lambda_\alpha,T,\infty}(y)\right)^{1-\alpha}
 =\mathrm{e}^{(\alpha-1)\lambda_\alpha T}w_{\alpha\mu}^\pi(y),\qquad\alpha>1.
 \label{eq:uncapped_renyi_identity}
\end{align}
With or without feedback, the Shannon and Sibson capacities equal the following information radii
\begin{equation}\label{eq:uncapped_radii}
 K_{1,T,\infty}=\frac{\mu T}{\mathrm{e}},\qquad
 K_{\alpha,T,\infty}=\lambda_\alpha T\quad(\alpha>1),
\end{equation}
where $\lambda_\alpha=\mu\alpha^{-1/(\alpha-1)}$. For $\alpha=1$, we recover the maximum mutual information for a fixed deadline~\cite{SV06} and the classical capacity per unit time~\cite{AV96}. For $\alpha>1$, the radius and its minimizing distribution agree with those obtained by Nakibo{\u g}lu~\cite{Nakiboglu2019} for Poisson processes with deterministic intensities in $[0,\mu]$.

\begingroup
\setlength{\abovedisplayskip}{6pt plus 2pt minus 2pt}\setlength{\belowdisplayskip}{6pt plus 2pt minus 2pt}
\section{Finite-Horizon Decoding}\label{sec:finite}
We now consider $L$ equiprobable messages. A deterministic encoder assigns one policy to each message. The resulting distribution on policies need not achieve either capacity in Section~\ref{sec:queue}. We first solve the one-packet problem and then determine how the optimal correct decoding probability decays as $L\to\infty$ for fixed $T$ and $N$. For arbitrary $L$, $T$, and $N$, we derive an upper bound with feedback and use Lemma~\ref{lem:matching} to obtain a lower bound without feedback. Table~\ref{tab:decoding_regimes} summarizes the results of Sections~\ref{sec:finite}--\ref{sec:gaussian}.

\begin{table}[!htbp]
\caption[Optimal decoding with and without departure feedback.]{Optimal decoding with and without departure feedback. We write $P_{\mathrm e}^*=1-P_{\mathrm c}^*$, $R_T=(\log L_T)/T$, $\Delta_T=\log L_T-K_{1,T,N_T}$, and $\kappa_T=\min\{N_T,\mu T/\mathrm e\}$.}\label{tab:decoding_regimes}
\centering\small
\setlength{\tabcolsep}{4pt}\renewcommand{\arraystretch}{1.20}
\begin{tabular*}{\linewidth}{@{\extracolsep{\fill}}lll@{}}
\toprule
\textbf{Regime} & \textbf{Main conclusion} & \textbf{Reference}\\
\midrule
\multicolumn{3}{@{}l}{\emph{What can we decode by a fixed deadline $T$?}}\\[2pt]
One packet, $L\ge 2$ & $P_{\mathrm c}^*=1-\frac{L-1}{L}\exp\!\left(-\frac{\mu T}{L-1}\right)$ & Proposition~\ref{prop:one_packet}\\[1pt]
Fixed $N$, $L\to\infty$ & $LP_{\mathrm c}^*\to\mathcal Z_N(\mu T)$ & Proposition~\ref{prop:envelope}\\
\midrule
\multicolumn{3}{@{}l}{\emph{What happens at a fixed limiting rate?}\quad $N_T=\lfloor\Gamma T\rfloor$, $\Gamma>0$, $R_T\to r$, $C=C(\Gamma)$}\\[2pt]
Below capacity, $r<C$ & $P_{\mathrm c}^*\to 1$ & Section~\ref{sec:asymptotic-radii}\\
Critical rate to capacity, $r_{1/2}\le r\le C$ & $-(\log P_{\mathrm e}^*)/T\to E_{\mathrm{sp}}^\Gamma(r)$ & Theorem~\ref{thm:reliability}\\
Above capacity, $r>C$ & $-(\log P_{\mathrm c}^*)/T\to E_{\mathrm{ch}}^\Gamma(r)$ & Theorem~\ref{th:channel_exp}\\
Cap activation, $\mu/\mathrm e<\Gamma<\mu$ & $E_{\mathrm{ch}}^\Gamma(r)>E_{\mathrm{ch}}^\infty(r)$ exactly when $r>r_{\mathrm c}$ & Proposition~\ref{prop:activation}\\
\midrule
\multicolumn{3}{@{}l}{\emph{How does decoding depend on a growing budget?}\quad $N_T\to\infty$, including $N_T=\infty$}\\[2pt]
Gaussian approximation, any $L_T$ & $P_{\mathrm c}^*=\Phi\!\left(-\frac{\Delta_T}{\sqrt{\kappa_T}}\right)+o(1)$ & Theorem~\ref{thm:message_gaussian}\\[2pt]
Moderate deviations & $-\log P_{\mathrm c}^*\sim\Delta_T^2/(2\kappa_T)$ & Theorem~\ref{thm:message_gaussian}\\
\quad $\Delta_T/\sqrt{\kappa_T}\to\infty$, $\Delta_T/\kappa_T\to0$ & & \\[-1pt]
Sublinear, $N_T/T\to0$ & $P_{\mathrm c}^*\to0$ if $R_T\to r>0$ & Section~\ref{sec:sparse}\\
Superlinear, $N_T/T\to\infty$ & $P_{\mathrm c}^*(L_T,T,N_T)\sim P_{\mathrm c}^*(L_T,T,\infty)$ & Corollary~\ref{cor:superlinear}\\
\quad with $L_T\ge 2$ & $P_{\mathrm e}^*(L_T,T,N_T)\sim P_{\mathrm e}^*(L_T,T,\infty)$ & Corollary~\ref{cor:superlinear}\\
\bottomrule
\end{tabular*}
\end{table}

\subsection[Decoding with a Fixed Packet Budget]{Decoding with a Fixed Packet Budget}
In the one-packet example of Section~\ref{sec:intro}, we considered the two closest injection times. We now account for all $L-1$ gaps between successive injection times to determine the optimal code.

\begin{proposition}[One Packet]\label{prop:one_packet}
For $L\ge2$ equiprobable messages and a packet budget of one, the optimal correct decoding probability is
\begin{equation}\label{eq:onepacket}
 P_{\mathrm{c},\mathrm{fb}}^*(L,T,1)=P_{\mathrm{c},\mathrm{nf}}^*(L,T,1)
 =1-\frac{L-1}{L}\exp\!\left(-\frac{\mu T}{L-1}\right).
\end{equation}
The transmitter achieves this probability by injecting the packet at $t_j=(j-1)T/(L-1)$ for message $j$, $1\le j\le L$.
\end{proposition}
\begin{proof}
Even with feedback, the message and the seeds determine the only injection time, since no departure can precede it. Fix the seeds and relabel the messages so that $0\le t_1\le\cdots\le t_L\le T$, using $t_j=T$ also for silence. Given a feasible departure at $y$, the likelihood $\mu\mathrm{e}^{-\mu(y-t_j)}$ increases with $t_j<y$. The maximum likelihood decoder thus chooses the largest $j$ with $t_j<y$. Given no departure, it chooses $L$, which maximizes $\mathrm{e}^{-\mu(T-t_j)}$. Hence, message $L$ is always decoded correctly. For $j<L$, up to an event of probability zero, decoding is correct precisely when the packet departs before $t_{j+1}$. Averaging gives
\begin{equation}\label{eq:onepacket_gaps}
 LP_{\mathrm c}=1+\sum_{j=1}^{L-1}\left(1-\mathrm{e}^{-\mu(t_{j+1}-t_j)}\right).
\end{equation}
The $L-1$ gaps sum to at most $T$. Since $1-\mathrm{e}^{-\mu x}$ is increasing and concave in $x$, Jensen's inequality gives~\eqref{eq:onepacket}, with equality when all the gaps equal $T/(L-1)$.
\end{proof}

\noindent In Proposition~\ref{prop:one_packet}, the deadline $T$ is fixed. Conversely, for a prescribed error probability $\varepsilon\in(0,1)$, solving $1-P_{\mathrm c}^*\le\varepsilon$ in~\eqref{eq:onepacket} gives the infimum of the feasible deadlines,
\begin{equation}\label{eq:onepacket_deadline}
 T_{L,\varepsilon}^*(1)=\frac{L-1}{\mu}\left[\log\frac{L-1}{L\varepsilon}\right]_+.
\end{equation}
It also follows from~\eqref{eq:onepacket} that if $L_T/T\to\ell>0$, then the optimal correct decoding probability converges to $1-\mathrm{e}^{-\mu/\ell}$. For fixed $T$, dividing~\eqref{eq:onepacket} by the probability $1/L$ of a correct guess gives
\[
 LP_{\mathrm c}^*(L,T,1)=1+(L-1)\left(1-\mathrm{e}^{-\mu T/(L-1)}\right)\mathrel{\xrightarrow{L\to\infty}} 1+\mu T=\mathcal Z_1(\mu T).
\]
An injection at $T$ is indistinguishable from silence. We may therefore assign the empty schedule to message~$L$ in Proposition~\ref{prop:one_packet}. The codebook then consists of all schedules with at most one injection on the uniform grid $\{jT/(L-1)\}_{j=0}^{L-2}$. For a general packet budget $N$, we choose a uniform grid of $J_0$ points and include all schedules with at most $N$ injections, allowing repeated injection times. The following proposition shows that the limiting gain over guessing is $\mathcal Z_N(\mu T)$.

\begin{samepage}\begin{proposition}[Many Messages]\label{prop:envelope}
For $N\ge0$ and $L\ge1$,
\begin{equation}\label{eq:envelope_upper}
 P_{\mathrm{c},\mathrm{fb}}^*(L,T,N)\le\min\left\{1,\frac{\mathcal Z_N(\mu T)}{L}\right\}.
\end{equation}
For each integer $J_0\ge1$ with $\binom{J_0+N}{N}\le L$,
\begin{equation}\label{eq:envelope_lower}
 P_{\mathrm{c},\mathrm{nf}}^*(L,T,N)\ge\frac{\mathcal Z_N(\mu T)}{L}
 \exp\!\left(-\frac{\mu NT}{J_0}\right).
\end{equation}
Consequently, for fixed $T,\mu,N$, we have, with and without feedback,
\begin{equation}\label{eq:envelope_limit}
 \lim_{L\to\infty}LP_{\mathrm c}^*(L,T,N)=\mathcal Z_N(\mu T)=\mathrm{e}^{K_{\infty,T,N}}.
\end{equation}
\end{proposition}\end{samepage}
\begin{proof}
Fix the seeds and let $w_j$ denote the departure density for message $j$. By equiprobability and~\eqref{eq:likelihood},
\begin{equation}\label{eq:likelihood_envelope}
 LP_{\mathrm c}\le\int\max_{1\le j\le L}w_j(y)\,\xi(\mathrm{d}y)
 \le\sum_{m=0}^{N}\mu^m\frac{T^m}{m!}=\mathcal Z_N(\mu T).
\end{equation}
Maximum likelihood decoding achieves equality in the first inequality. The second follows since $w_j(y)\le\mu^m$ for $m$ departures and the ordered departure times occupy a region of volume $T^m/m!$. Averaging over the seeds gives~\eqref{eq:envelope_upper}.

To approach this bound without feedback, divide $[0,T)$ into $J_0$ equal intervals. Use all schedules of at most $N$ injections at their left endpoints, allowing repetitions. Including the empty schedule gives $\sum_{n=0}^N\binom{J_0+n-1}{n}=\binom{J_0+N}{N}$ schedules. Repeat schedules as needed for $L$ messages. For any $m\le N$ departures away from the interval boundaries, the codebook contains a schedule with $a_i$ the left endpoint of the interval containing $y_i$, $1\le i\le m$. Since $\max\{a_i,y_{i-1}\}<y_i$ with $y_0=0$, this sequence is feasible. Each service lasts at most $T/J_0$, so that
\begin{equation}\label{eq:grid_busy}
 B_T^a(y)=\sum_{i=1}^m\left(y_i-\max\{a_i,y_{i-1}\}\right)\le\frac{NT}{J_0}.
\end{equation}
Thus, the maximum density is at least $\mu^m\mathrm{e}^{-\mu NT/J_0}$ almost everywhere, including at the empty sequence. Integrating gives~\eqref{eq:envelope_lower}. For fixed $N\ge1$, the largest admissible $J_0$ is asymptotic to $(N!L)^{1/N}$. Hence, the relative gap is $O(L^{-1/N})$, proving~\eqref{eq:envelope_limit}. For $N=0$, the receiver can only guess.
\end{proof}

\noindent For fixed $T$ and $N$, the factor $\mathrm{e}^{-\mu NT/J_0}$ in~\eqref{eq:envelope_lower} approaches one as we refine the grid. When $T$ and $N$ grow with $L$, the constraint $\binom{J_0+N}{N}\le L$ may prevent this convergence. We next derive the bounds used in Sections~\ref{sec:exponents} and~\ref{sec:gaussian} to study decoding when all three parameters grow together.

\subsection[Converse and Matched Coding]{Converse and Matched Coding}\label{sec:task-bounds}
Let $\mathcal D=\{\widehat J=J\}$ be the correct decoding event. If the departure sequence $Y$ is independent of $J$ and the seeds, then $\Pb\{\mathcal D\}=1/L$. Following the R\'enyi divergence formulation of Arimoto's converse~\cite{Arimoto1973,PV10}, we use~\eqref{eq:radii_row_moment} to bound the increase in this probability under the actual departure law.
\begin{lemma}[R\'enyi Decoding Bound]\label{lem:task_bounds}
For integers $L\ge1$ and $N\ge0$, $T>0$, and $\alpha>1$,
\begin{equation}\label{eq:joint_event_holder}
 P_{\mathrm{c},\mathrm{fb}}^*(L,T,N)
 \le\min\left\{1,\exp\!\left[-\left(1-\frac{1}{\alpha}\right)
       (\log L-K_{\alpha,T,N})\right]\right\}.
\end{equation}
\end{lemma}
\begin{proof}
Fix a feedback code. Let $\mathsf P$ denote the joint law of the message $J$, the three random seeds, the departure sequence $Y$, and the estimate $\widehat J$. Under $\mathsf Q_\alpha$, we retain the joint law of $J$ and the seeds but draw $Y\sim Q_\alpha$ independently of them. The decoder uses only $Y$, the shared seed, and its private seed. Thus, $\widehat J$ is independent of $J$ under $\mathsf Q_\alpha$. Since we consider $L$ equiprobable messages, $J$ is uniform on $\{1,\ldots,L\}$, so $\mathsf Q_\alpha(\mathcal D)=1/L$.

Given $J$ and the seeds, the injection policy $\pi$ is fixed. The conditional density of $Y$ is $w_\mu^\pi$ under $\mathsf P$ and $q_\alpha$ under $\mathsf Q_\alpha$. Since the decoding rule is the same under both laws, the joint likelihood ratio is $w_\mu^\pi(Y)/q_\alpha(Y)$. Averaging~\eqref{eq:radii_row_moment} over $J$ and the seeds gives
\begin{equation}\label{eq:decoding_row_moment}
 \Eb_{\mathsf Q_\alpha}\left[
 \left(\frac{\mathrm{d}\mathsf P}{\mathrm{d}\mathsf Q_\alpha}\right)^\alpha\right]
 =\mathrm{e}^{(\alpha-1)K_\alpha}.
\end{equation}
By a change of measure from $\mathsf P$ to $\mathsf Q_\alpha$, we obtain
\begin{equation}\label{eq:decoding_holder_step}
 \mathsf P(\mathcal D)
 =\Eb_{\mathsf Q_\alpha}\!\left[\frac{\mathrm{d}\mathsf P}{\mathrm{d}\mathsf Q_\alpha}\one\{\mathcal D\}\right]
 \le\left(\Eb_{\mathsf Q_\alpha}\!\left[\left(\frac{\mathrm{d}\mathsf P}{\mathrm{d}\mathsf Q_\alpha}\right)^\alpha\right]\right)^{\frac{1}{\alpha}}
 \mathsf Q_\alpha(\mathcal D)^{1-\frac{1}{\alpha}}
 =\mathrm{e}^{(1-\frac{1}{\alpha})K_\alpha}L^{-(1-\frac{1}{\alpha})},
\end{equation}
where we applied H\"older's inequality with exponents $\alpha$ and $\alpha/(\alpha-1)$. The last equality follows from~\eqref{eq:decoding_row_moment} and $\mathsf Q_\alpha(\mathcal D)=1/L$. Finally,~\eqref{eq:joint_event_holder} is obtained by taking the supremum over feedback codes and using $P_{\mathrm c}\le1$.
\end{proof}

\noindent Letting $\alpha\to\infty$ in~\eqref{eq:joint_event_holder} of Lemma~\ref{lem:task_bounds} recovers~\eqref{eq:envelope_upper} in Proposition~\ref{prop:envelope}, since $K_{\alpha,T,N}\to K_{\infty,T,N}=\log\mathcal Z_N(\mu T)$.

At a fixed rate above capacity, correct decoding becomes rare as $T$ grows. In Section~\ref{sec:exponents}, we will first decode reliably at a faster service rate $v>\mu$ and then use a change of measure to bound the correct decoding probability at $\mu$ from below. For a schedule $a$ and any $v>0$, let $w_v^a$ and $B_T^a$ denote the departure density and busy time. For $0<\lambda<v$, draw $L$ schedules independently as in Lemma~\ref{lem:matching}, one per message. Let $A$ denote the transmitted schedule. At rate $v$, the output $Y$ then has law $Q_{\lambda,T,N}$. For $Y$ feasible under $A$, let $B_T=B_T^A(Y)$ and define the information density and the log likelihood ratio, respectively, as
\begin{align}
 &I_{v,\lambda}=\log\frac{w_v^A(Y)}{q_{\lambda,T,N}(Y)}
 =\log\mathcal Z_N(\lambda T)+M\log\frac{v}{\lambda}-vB_T,
 \label{eq:matched_task_information}\\
 &Z_v=\log\frac{w_v^A(Y)}{w_\mu^A(Y)}
 =M\log\frac{v}{\mu}-(v-\mu)B_T.
 \label{eq:matched_task_cost}
\end{align}
We use $I_{v,\lambda}$ to decode and $Z_v$ to transfer the bound from the auxiliary service rate $v$ to the actual service rate $\mu$. Specifically, the receiver looks for a unique message whose schedule satisfies $I_{v,\lambda}>\log L+\gamma$, setting $I_{v,\lambda}=-\infty$ if $Y$ is infeasible under that schedule. By output matching, the probability that any competing schedule passes this test is at most $\mathrm{e}^{-\gamma}$ under random coding at $v$. With the codebook and decoder fixed, the same pairs $(J,Y)$ lead to correct decoding at both rates. We count only those pairs for which $Z_v\le t$. By~\eqref{eq:matched_task_cost}, their probability at $\mu$ is at least $\mathrm{e}^{-t}$ times their probability at $v$. The following lemma summarizes the above decoding argument.

\begin{lemma}[Matched Coding Bound]\label{lem:matched_task_code}
For $0<\lambda<v$, an integer $L\ge1$, $\gamma>0$, and $t\in\mathbb R$, there exists a deterministic no-feedback code obeying the packet budget whose correct decoding probability $P_{\mathrm{c},\mu}$ at service rate $\mu$ satisfies
\begin{equation}\label{eq:matched_task_bound}
 P_{\mathrm{c},\mu}\ge \mathrm{e}^{-t}
 \left[\Pb_{v,\lambda}\left\{
 I_{v,\lambda}>\log L+\gamma,\ Z_v\le t
 \right\}-\mathrm{e}^{-\gamma}\right]_+,
\end{equation}
where $\Pb_{v,\lambda}$ denotes the joint law of $(A,Y)$ at rate $v$.
\end{lemma}
\begin{proof}
\emph{Step 1. Threshold decoding.} Let $P_A$ denote the law of the schedule in Lemma~\ref{lem:matching}, with $\Xi$ and $G_0$ drawn as in~\eqref{eq:matcher_sampler}. Following~\cite{PPV10}, we draw $L$ schedules independently from $P_A$ to form a codebook $\mathcal C=(A_1,\ldots,A_L)$. Let $\tau=\log L+\gamma$ be the decoding threshold. By~\eqref{eq:matched_task_information}, the receiver declares $j$ for output $y$ if $j$ is the unique index satisfying $w_v^{A_j}(y)>\mathrm{e}^\tau q_{\lambda,T,N}(y)$. Otherwise, it declares a fixed message. Suppose that $J=j$ and the service rate is $v$. Then $(A_j,Y)\sim\Pb_{v,\lambda}$ and each competing schedule $A_\ell$, $\ell\ne j$, is independent of $(A_j,Y)$. For almost every output $y$, we have
\begin{equation}\label{eq:matched_competitor_mean}
 \Eb_{A_\ell}\!\left[\frac{w_v^{A_\ell}(y)}{q_{\lambda,T,N}(y)}\right]
 =\frac{\int w_v^{a'}(y)\,P_A(\mathrm{d}a')}{q_{\lambda,T,N}(y)}=1,
\end{equation}
where the last equality follows since $P_A$ induces the departure density $q_{\lambda,T,N}$ at rate $v$. Given $A_j=a$ and $Y=y$, each competing schedule passes the test with probability at most $\mathrm{e}^{-\tau}$ by Markov's inequality. Taking the union bound over the $L-1$ competitors gives
\begin{equation}\label{eq:matched_competitor_bound}
 \Pb\left\{\exists\ell\ne j:
   \frac{w_v^{A_\ell}(y)}{q_{\lambda,T,N}(y)}>\mathrm{e}^\tau
   \,\middle|\, J=j,A_j=a,Y=y\right\}
 \le (L-1)\mathrm{e}^{-\tau}\le \mathrm{e}^{-\gamma}.
\end{equation}

\emph{Step 2. Selecting a codebook.} Let $\Pb_v^{\mathcal C}$ denote the law of $(J,Y)$ for a given codebook at rate $v$. If $I_{v,\lambda}>\tau$, an error requires a competing schedule to pass the test. We draw the codewords $A_1,\ldots,A_L$ independently from $P_A$ and independently of $J$, so $A_J\sim P_A$ and $(A_J,Y)\sim\Pb_{v,\lambda}$. Subtracting the bound in~\eqref{eq:matched_competitor_bound} from the probability of $\{I_{v,\lambda}>\tau,Z_v\le t\}$ and taking the positive part gives
\begin{equation}\label{eq:matched_ensemble_restricted}
 \Eb_{\mathcal C}\Pb_v^{\mathcal C}\{\mathcal D,Z_v\le t\}
 \ge \left[\Pb_{v,\lambda}\{I_{v,\lambda}>\tau,Z_v\le t\}-\mathrm{e}^{-\gamma}\right]_+.
\end{equation}
The left-hand side of~\eqref{eq:matched_ensemble_restricted} is the expectation of $\Pb_v^{\mathcal C}\{\mathcal D,Z_v\le t\}$ over codebooks. Hence, there exists a codebook $\mathcal C$ for which this probability is at least the right-hand side of~\eqref{eq:matched_ensemble_restricted}.

\begin{samepage}\emph{Step 3. Decoding at service rate $\mu$.} We keep the selected codebook and decoder fixed. Since feasibility and the law of $J$ are unchanged,~\eqref{eq:matched_task_cost} gives the likelihood ratio $\mathrm{e}^{-Z_v}$ of $(J,Y)$ at $\mu$ relative to $v$. Thus,
\begin{equation}\label{eq:tilted_transfer}
 P_{\mathrm{c},\mu}=\Eb_v^{\mathcal C}\!\left[\mathrm{e}^{-Z_v}\one\{\mathcal D\}\right]
 \ge \mathrm{e}^{-t}\Pb_v^{\mathcal C}\{\mathcal D,Z_v\le t\}.
\end{equation}
Combining~\eqref{eq:matched_ensemble_restricted} and~\eqref{eq:tilted_transfer} for the selected codebook proves~\eqref{eq:matched_task_bound}. We remark that each schedule specifies at most $N$ injections in advance, so changing the service rate cannot violate the packet budget.
\end{samepage}
\end{proof}

\noindent For the uncapped queue ($N=\infty$), Lemma~\ref{lem:task_bounds} holds with $K_{\alpha,T,\infty}=\lambda_\alpha T$ by Appendix~\ref{app:uncapped-proof}. In Lemma~\ref{lem:matched_task_code}, take $G=G_0$ and let the later injections form an independent Poisson process of rate $\lambda$. This schedule is finite almost surely and induces $Q_{\lambda,T,\infty}$ at service rate $v$.

The following corollary uses the first two moments of the information density in Lemma~\ref{lem:matched_task_code} to bound $P_{\mathrm c}$ in terms of the gap $K_1-\log L$. We will use this bound in later sections to prove reliable decoding below capacity, analyze fixed packet budgets, and derive the Gaussian limit.
\begin{corollary}[Decoding Below the Radius]\label{lem:sparse_interface}
If $\log L\le K_{1,T,N}-\Delta$ for some $\Delta>0$, there exists a deterministic code without feedback such that
\begin{equation}\label{eq:sparse_interface}
 P_{\mathrm{c}}\ge 1-\frac{4\min\{N,\mu T\}}{\Delta^2}-\mathrm{e}^{-\frac{\Delta}{2}}.
\end{equation}
\end{corollary}
\begin{proof}
\leavevmode Take $v=\mu$, $\lambda=\mu/\mathrm e$, and $t=0$ in~\eqref{eq:matched_task_bound} of Lemma~\ref{lem:matched_task_code}. Then $Z_\mu=0$ and $I_{\mu,\mu/\mathrm e}=K_1+S_\mu$. For $0<\gamma<\Delta$, the error probability is at most $\Pb_{\mu,\mu/\mathrm e}\{S_\mu\le-(\Delta-\gamma)\}+\mathrm e^{-\gamma}$. By~\eqref{eq:martingale} for finite $N$ and~\eqref{eq:uncapped_score_moments} for $N=\infty$, Chebyshev's inequality bounds the first term by $\min\{N,\mu T\}/(\Delta-\gamma)^2$. Finally, choosing $\gamma=\Delta/2$ gives~\eqref{eq:sparse_interface}.
\end{proof}

\section{Decoding Exponents}\label{sec:exponents}
Consider a sequence of codes whose message rate approaches $r$, i.e., $R_T=(\log L_T)/T\to r$. To determine capacity in Section~\ref{sec:asymptotic-radii}, we assume that $N_T/T\to\Gamma\in(0,\infty)$. For $N_T=\lfloor\Gamma T\rfloor$, we study the correct decoding exponent above capacity in Section~\ref{sec:channel-exponent} and the error exponent below capacity in Section~\ref{sec:reliability}.

\subsection[Asymptotic Information Radii]{Asymptotic Information Radii}\label{sec:asymptotic-radii}
To apply the R\'enyi decoding bound (Lemma~\ref{lem:task_bounds}) in the converse, we need the limit of $K_{\alpha,T,N_T}/T$ for each fixed $\alpha>1$. For achievability, we take $v=\alpha\mu$ and $\lambda=\lambda_\alpha$ in the matched coding bound (Lemma~\ref{lem:matched_task_code}) and study the departure rate $M/T$ under the auxiliary output law $Q_{\lambda_\alpha,T,N_T}$. Specifically, $\mathcal Z_{N_T}(\lambda_\alpha T)$ determines both quantities. Its logarithm gives the radius, and its normalized terms give the departure count probabilities. The following lemma, proved in Appendix~\ref{app:count}, yields both limits.

\begin{lemma}[Radius and Departure Count]\label{lem:resource_asymptotics}
Let $z=\lambda T>0$ and let $N$ be a positive integer or $\infty$. Under $Q_{\lambda,T,N}$, the departure count $M$ has the distribution of $X\sim\Pois(z)$ given $X\le N$. Let $\kappa=\min\{N,z\}$ denote the typical departure count. Then
\begin{equation}\label{eq:count_mean}
 z\frac{\mathrm{d}}{\mathrm{d}z}\log\mathcal Z_N(z)=\Eb M\le\kappa.
\end{equation}
As $\kappa\to\infty$ we have $\Eb M/\kappa\to1$ and
\begin{equation}\label{eq:radius_rate_maximum}
 \log\mathcal Z_N(z)=\kappa\left(1+\log\frac{z}{\kappa}\right)+O(\log\kappa).
\end{equation}
Further, for every $\varepsilon>0$, there is a constant $c_\varepsilon>0$ such that, for all sufficiently large $\kappa$,
\begin{equation}\label{eq:resource_count}
 \Pb\{|M-\kappa|>\varepsilon\kappa\}\le\mathrm{e}^{-c_\varepsilon\kappa}.
\end{equation}
\end{lemma}

\noindent For $1\le\alpha\le\infty$, let $d_\alpha=\min\{\Gamma,\lambda_\alpha\}$ denote the limiting departure rate. With $N=N_T$ and $z=\lambda_\alpha T$, we have $\kappa/T\to d_\alpha$. In Lemma~\ref{lem:resource_asymptotics},~\eqref{eq:resource_count} gives $M/T\to d_\alpha$ in probability under $Q_{\lambda_\alpha,T,N_T}$, and~\eqref{eq:radius_rate_maximum} gives $K_{\alpha,T,N_T}/T\to C_\alpha(\Gamma)$, where the limiting order-$\alpha$ information radius per unit time is
\begin{equation}\label{eq:calpha}
 C_\alpha(\Gamma)=d_\alpha\left(1+\log\frac{\lambda_\alpha}{d_\alpha}\right)
 =\begin{cases}
 \lambda_\alpha,&\Gamma\ge\lambda_\alpha,\\
 \Gamma\left(1+\log\frac{\lambda_\alpha}{\Gamma}\right),&0<\Gamma<\lambda_\alpha.
 \end{cases}
\end{equation}
For the linear budget $N_T=\lfloor\Gamma T\rfloor$, $K_{\alpha,T,N_T}=TC_\alpha(\Gamma)+O(\log T)$. At $\alpha=1$,~\eqref{eq:calpha} recovers Shannon capacity
\begin{equation}\label{eq:cap_rate}
 C\coloneqq C(\Gamma)=C_1(\Gamma)=d_1\log\frac{\mu}{d_1},\qquad d_1=\min\!\left\{\Gamma,\frac{\mu}{\mathrm{e}}\right\}.
\end{equation}
To verify that this is indeed the operational capacity, first suppose $r<C$. Since $(K_{1,T,N_T}-\log L_T)/T\to C-r>0$, we can take $\Delta=(C-r)T/2$ in Corollary~\ref{lem:sparse_interface} for all sufficiently large $T$. Both error terms in~\eqref{eq:sparse_interface} vanish as $\Delta$ grows linearly, so $P_{\mathrm{c},\mathrm{nf}}^*\to1$. If $r>C$, continuity of $C_\alpha(\Gamma)$ at $\alpha=1$ allows us to choose a fixed $\alpha>1$ with $r>C_\alpha(\Gamma)$. Since $(\log L_T-K_{\alpha,T,N_T})/T\to r-C_\alpha(\Gamma)>0$, Lemma~\ref{lem:task_bounds} gives exponential decay of $P_{\mathrm{c},\mathrm{fb}}^*$. To conclude, the capacity is $C=C(\Gamma)$ and remains the same with and without departure feedback.

By~\eqref{eq:calpha}, $C_\alpha(\Gamma)$ saturates at $\Gamma=\lambda_\alpha$ (Fig.~\ref{fig:cap_exponent}). For $\mu/\mathrm{e}<\Gamma<\lambda_\alpha$, a larger budget still increases $C_\alpha(\Gamma)$ even though Shannon capacity has saturated. For superlinear budgets, $\kappa=\lambda_\alpha T$ eventually, so~\eqref{eq:radius_rate_maximum} in Lemma~\ref{lem:resource_asymptotics} gives $K_{\alpha,T,N_T}/T\to\lambda_\alpha$.

\begin{figure}[!htbp]
\centering\includegraphics[width=0.88\linewidth]{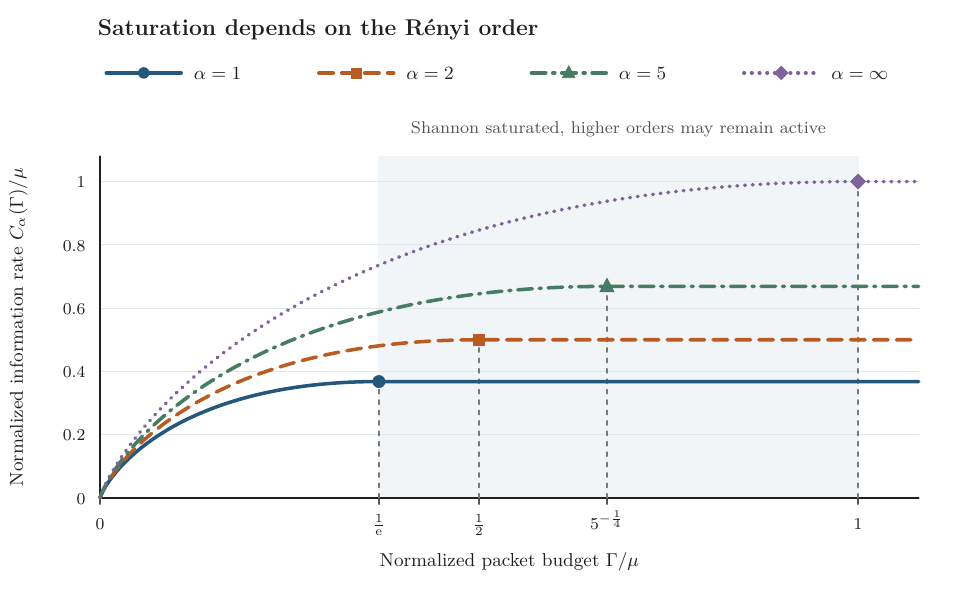}
\caption{The rate $C_\alpha(\Gamma)$ saturates at $\Gamma=\lambda_\alpha$ (markers). In the shaded range $\mu/\mathrm{e}<\Gamma<\mu$, Shannon capacity is constant while higher-order rates can still increase. We use $C_\alpha(0)=0$ by continuity and $\lambda_\infty=\mu$.}\label{fig:cap_exponent}
\end{figure}

\begin{samepage}\begin{remark}[Hard Packet Budget and Average Intensity]\leavevmode\label{rem:poisson_saturation}
The queue allows at most $\lfloor\Gamma T\rfloor$ injections on every realization, so $M\le\lfloor\Gamma T\rfloor$. In the Poisson channel without feedback, the transmitter chooses an intensity $x(t)\in[0,\mu]$ with $\int_0^T x(t)\,\mathrm{d}t\le\Gamma T$~\cite{Nakiboglu2019}. The integral is the expected output count for that waveform, and the actual count can exceed $\Gamma T$. In both models, Shannon capacity saturates at $\Gamma=\mu/\mathrm{e}$. For $\alpha>1$, the saturation threshold is $\Gamma=\lambda_\alpha$ in the queue by~\eqref{eq:calpha} and $\Gamma=\lambda_\alpha/\alpha$ in the Poisson channel~\cite{Nakiboglu2019}. Thus, for $\mu/4<\Gamma<\mu/2$, increasing $\Gamma$ still increases the order-two capacity of the queue while that of the Poisson channel is constant.
\end{remark}\end{samepage}

\subsection[Correct Decoding Exponent]{Correct Decoding Exponent}\label{sec:channel-exponent}
For the rest of this section, let $N_T=\lfloor\Gamma T\rfloor$ with $\Gamma>0$. Above capacity, the order $\alpha$ in the feedback bound of Lemma~\ref{lem:task_bounds} determines the auxiliary service rate $\alpha\mu$ for coding without feedback in Lemma~\ref{lem:matched_task_code}. After optimization over $\alpha$, the bounds agree on the exponential scale and give the exact correct decoding exponent
\begin{equation}\label{eq:Ech}
 E_{\mathrm{ch}}^{\Gamma}(r)=\sup_{\alpha>1}\frac{\alpha-1}{\alpha}
 \left[r-C_\alpha(\Gamma)\right].
\end{equation}
Setting $C_\alpha(\infty)=\lambda_\alpha$ recovers the uncapped exponent $E_{\mathrm{ch}}^\infty(r)$ of Wagner and Anantharam~\cite{WA04} for $r>C(\infty)=\mu/\mathrm{e}$. Indeed, taking $\rho=1/\alpha-1$ in their parametrization gives~\eqref{eq:tilted_information_limit} and~\eqref{eq:tilted_cost_limit} with $d_\alpha=\lambda_\alpha$. For message rates above capacity, i.e., $r>C$, let $\alpha_r$ denote the unique maximizing order in~\eqref{eq:Ech}. As shown in Appendix~\ref{app:max-order}, if $\lambda_{\alpha_r}\ge\Gamma$, the exponent is given by
\begin{equation}\label{eq:binding_channel_exponent}
 E_{\mathrm{ch}}^\Gamma(r)=r-\Gamma\log\left(\frac{\mu}{\Gamma}\right)-\Gamma+\mu \mathrm{e}^{-\frac{r}{\Gamma}}.
\end{equation}

\begin{theorem}[Correct Decoding Exponent]\label{th:channel_exp}
Fix $\Gamma>0$. If $R_T\to r\ge0$ and $N_T=\lfloor\Gamma T\rfloor$, then
\begin{equation}\label{eq:channel_exp}
 -\lim_{T\to\infty}\frac{1}{T}\log P_{\mathrm{c},\mathrm{fb}}^*(L_T,T,N_T)
 =E_{\mathrm{ch}}^{\Gamma}(r),
\end{equation}
with the same limit without feedback. The exponent vanishes for $r\le C$ and is positive for $r>C$.
\end{theorem}
\begin{proof}
\leavevmode We first derive a lower bound on the exponent with feedback. To match it without feedback, we use the same order $\alpha$ to choose a faster queue. Its information density controls both the decoding error in that queue and the cost of returning to the actual service rate.

\emph{Step 1. Converse.} Fix $\alpha>1$. Taking logarithms in Lemma~\ref{lem:task_bounds} and using~\eqref{eq:calpha} gives
\begin{equation}\label{eq:exponent_converse_order}
 \liminf_{T\to\infty}-\frac{1}{T}
 \log P_{\mathrm{c},\mathrm{fb}}^*(L_T,T,N_T)
 \ge \frac{\alpha-1}{\alpha}[r-C_\alpha(\Gamma)].
\end{equation}
Taking the supremum over $\alpha>1$ gives the lower bound $E_{\mathrm{ch}}^\Gamma(r)$.

\emph{Step 2. Decoding in the auxiliary queue.} Set $v=\alpha\mu$ and $\lambda=\lambda_\alpha$ in Lemma~\ref{lem:matched_task_code}. For every feasible pair $(A,Y)$, taking logarithms in~\eqref{eq:renyi_identity} and using~\eqref{eq:matched_task_information} and~\eqref{eq:matched_task_cost} gives
\[
 Z_v=\frac{\alpha-1}{\alpha}\left(I_{v,\lambda_\alpha}-K_{\alpha,T,N_T}\right).
\]
Thus, it suffices to determine the limit of $I_{v,\lambda_\alpha}/T$. By Lemmas~\ref{lem:matching} and~\ref{lem:resource_asymptotics}, $M/T\to d_\alpha$ in probability. Write $\Eb_{v,\lambda}$ for expectation under the law $\Pb_{v,\lambda}$. Averaging~\eqref{eq:martingale} over the schedules gives $\Eb_{v,\lambda_\alpha}S_v^2\le\min\{N_T,vT\}$ for $S_v=M-vB_T$. For every $\varepsilon>0$, Chebyshev's inequality gives $\Pb_{v,\lambda_\alpha}\{|S_v|>\varepsilon T\}\le\min\{N_T,vT\}/(\varepsilon^2T^2)\to0$. It follows that
\begin{equation}\label{eq:tilted_score_concentration}
 \frac{S_v}{T}\longrightarrow0,\qquad \frac{vB_T}{T}=\frac{M-S_v}{T}\longrightarrow d_\alpha\quad\text{in probability}.
\end{equation}
Substituting these limits and $K_{\alpha,T,N_T}/T\to C_\alpha(\Gamma)$ into~\eqref{eq:matched_task_information} and the identity above gives
\begin{align}
 &\frac{I_{v,\lambda_\alpha}}{T}\longrightarrow
 C_\alpha(\Gamma)+d_\alpha\log\frac{\alpha\mu}{\lambda_\alpha}-d_\alpha
 =d_\alpha\log\frac{\alpha\mu}{d_\alpha}\eqqcolon r_\alpha\quad\text{in probability},
 \label{eq:tilted_information_limit}\\
 &\frac{Z_v}{T}\longrightarrow
 d_\alpha\left(\log\alpha-1+\frac{1}{\alpha}\right)\eqqcolon\ell_\alpha\quad\text{in probability}.
 \label{eq:tilted_cost_limit}
\end{align}
In particular, $\ell_\alpha=(1-1/\alpha)[r_\alpha-C_\alpha(\Gamma)]$. This is precisely the converse bound in~\eqref{eq:exponent_converse_order} evaluated at $r_\alpha$.

\emph{Step 3. Matching the bounds.} Suppose $r\ge C$ and set $\gamma_T=\sqrt{\mu T}$. By~\eqref{eq:tilted_information_limit}, the normalized gap $(I_{v,\lambda_\alpha}-\log L_T-\gamma_T)/T$ converges in probability to $r_\alpha-r$. If $r_\alpha=r$, this limit alone would leave the sign of the gap undetermined. Since $r_\alpha$ varies continuously from $C$ to infinity, we can choose $\alpha>1$ with $r_\alpha=r+\delta$ for any fixed $\delta>0$. The gap is then positive with probability tending to one. By~\eqref{eq:tilted_cost_limit}, $Z_v\le t=T(\ell_\alpha+\varepsilon)$ also holds with probability tending to one for any $\varepsilon>0$. Thus,
\begin{equation}\label{eq:tilted_reliable_event}
 \Pb_{v,\lambda_\alpha}\{
 I_{v,\lambda_\alpha}>\log L_T+\gamma_T,
 Z_v\le T(\ell_\alpha+\varepsilon)\}\longrightarrow1.
\end{equation}
By~\eqref{eq:tilted_reliable_event} and $\gamma_T\to\infty$, the bracket below tends to one. The matched coding bound~\eqref{eq:matched_task_bound} in Lemma~\ref{lem:matched_task_code} gives
\begin{align}
 &P_{\mathrm{c},\mathrm{nf}}^*(L_T,T,N_T)
 \ge \mathrm{e}^{-t}\left[1-\Pb_{v,\lambda_\alpha}\!\left\{I_{v,\lambda_\alpha}\le\log L_T+\gamma_T\ \text{or}\ Z_v>t\right\}-\mathrm{e}^{-\gamma_T}\right]_+,
 \notag\\
 &\limsup_{T\to\infty}-\frac{1}{T}\log P_{\mathrm{c},\mathrm{nf}}^*
 \le\ell_\alpha+\varepsilon.
 \label{eq:exponent_achievable_order}
\end{align}
Letting $\varepsilon\downarrow0$ in~\eqref{eq:exponent_achievable_order} gives
\[
 \limsup_{T\to\infty}-\frac{1}{T}\log P_{\mathrm{c},\mathrm{nf}}^*\le\ell_\alpha=\frac{\alpha-1}{\alpha}\left[r-C_\alpha(\Gamma)+\delta\right]\le E_{\mathrm{ch}}^\Gamma(r)+\delta.
\]
Finally, letting $\delta\downarrow0$ proves~\eqref{eq:channel_exp} for both code classes since $P_{\mathrm{c},\mathrm{nf}}^*\le P_{\mathrm{c},\mathrm{fb}}^*$.

For $r<C$, Section~\ref{sec:asymptotic-radii} gives $P_{\mathrm c}^*\to1$ for both code classes, so the correct decoding exponent is zero. Since $C_\alpha(\Gamma)\ge C$ and $C_\alpha(\Gamma)\to C$ as $\alpha\downarrow1$,~\eqref{eq:Ech} is zero for $r\le C$ and positive for $r>C$.
\end{proof}

\noindent For $r>C$, Appendix~\ref{app:max-order} gives $E_{\mathrm{ch}}^\Gamma(r)=\ell_{\alpha_r}$, where the maximizing order $\alpha_r$ uniquely solves $r_{\alpha_r}=r$.

\begin{remark}[Role of Exact Matching]\label{rem:matching}
For achievability in Theorem~\ref{th:channel_exp}, we can also start with the uncapped stationary queue. For $r<r_\alpha$, take $v=\alpha\mu$ and $\lambda<d_\alpha$ with $r<\lambda\log(v/\lambda)$. The geometric initial batch size $G_0$ and the later arrival count $X\sim\Pois(\lambda T)$ are independent. Keep the decoder fixed and replace over-budget schedules by silence. Since the other messages are unaffected, the loss on the left-hand side of~\eqref{eq:matched_ensemble_restricted} in the proof of Lemma~\ref{lem:matched_task_code} is at most
\[
 \Pb\{G_0+X>N_T\}\le\frac{\Eb[(G_0+X-\lambda T)^2]}{(\Gamma-\lambda)^2T^2}=\frac{\Eb G_0^2+\lambda T}{(\Gamma-\lambda)^2T^2}\longrightarrow0.
\]
Since $M/T$ and $vB_T/T$ tend to $\lambda$ in probability,~\eqref{eq:matched_task_information}--\eqref{eq:matched_task_cost} and Step~3 in the proof of Theorem~\ref{th:channel_exp} bound the exponent by $\lambda(\log\alpha-1+1/\alpha)$. Letting $\lambda\uparrow d_\alpha$ gives $\ell_\alpha$. We further comment that exact output matching simplifies both the achievability argument in Theorem~\ref{th:channel_exp} and the proof of the Gaussian lower bound in Section~\ref{sec:gaussian}. For the latter, a uniform bound on the density ratio $p_\mu/q_1$ may suffice.
\end{remark}

\subsubsection[Cap Activation and the Second Derivative]{Cap Activation and the Second Derivative}\label{sec:cap-consequences}
We first compute the gain in the order-$\alpha$ radius from one additional packet. Fix $1\le\alpha\le\infty$, let $N=N_T$ with $N_T/T\to\Gamma\in(0,\infty)$, and set $z=\lambda_\alpha T$ as before. Under $Q_{\lambda_\alpha,T,N}$, we have $\Pb\{M<N\}=\mathcal Z_{N-1}(z)/\mathcal Z_N(z)=\Eb M/z$ by~\eqref{eq:count_mean} in Lemma~\ref{lem:resource_asymptotics}. Hence,
\begin{equation}\label{eq:packetgain}
 K_{\alpha,T,N}-K_{\alpha,T,N-1}=-\log\Pb\{M<N\}
 =\log\frac{\lambda_\alpha T}{\Eb M}
 \longrightarrow\left[\log\frac{\lambda_\alpha}{\Gamma}\right]_+,
\end{equation}
where the limit follows from $\Eb M/T\to d_\alpha=\min\{\Gamma,\lambda_\alpha\}$ in Lemma~\ref{lem:resource_asymptotics}.

\begin{samepage}Suppose $\mu/\mathrm{e}<\Gamma<\mu$. The limiting gain is zero at order one and positive precisely when $\lambda_\alpha>\Gamma$. Let $\alpha_{\mathrm c}$ solve $\lambda_{\alpha_{\mathrm c}}=\Gamma$. By~\eqref{eq:tilted_information_limit}, the maximizing order $\alpha_r$ reaches $\alpha_{\mathrm c}$ at $r_{\mathrm c}=r_{\alpha_{\mathrm c}}=\Gamma\log(\alpha_{\mathrm c}\mu/\Gamma)$. Beyond $r_{\mathrm c}$, the departure rate $d_{\alpha_r}$ stays at $\Gamma$, so the auxiliary service rate $\alpha_r\mu$ must increase faster with $r$. This explains the jump in the second derivative despite the continuous slope $1-1/\alpha_r$ (Fig.~\ref{fig:activation} and Proposition~\ref{prop:activation}).\par\end{samepage}

\begin{figure}[!htbp]
\centering\includegraphics[width=0.88\linewidth]{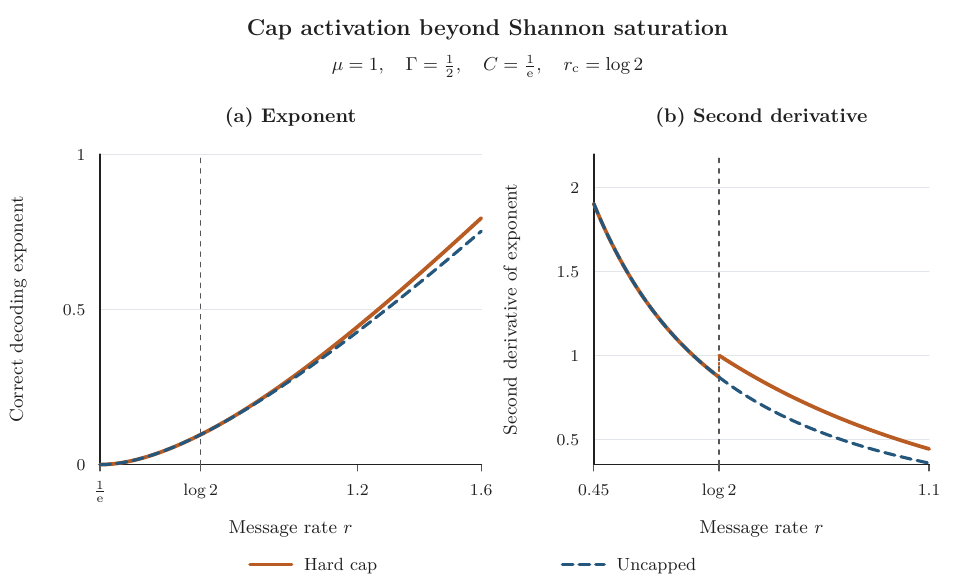}
\caption[Correct decoding exponent and its second derivative.]{Correct decoding exponent and its second derivative with respect to $r$ for $\mu=1$ and $\Gamma=1/2$. At $r_{\mathrm{c}}=\log 2$, the capped and uncapped exponents have the same value and slope. The second derivative of the capped exponent jumps upward there. For $r>r_{\mathrm{c}}$, the capped exponent is strictly larger.}\label{fig:activation}
\end{figure}
\begin{samepage}\begin{proposition}[Cap Activation Threshold]\leavevmode\label{prop:activation}
For $\mu/\mathrm{e}<\Gamma<\mu$, the equation $\lambda_{\alpha_{\mathrm{c}}}=\Gamma$ has a unique solution $\alpha_{\mathrm{c}}>1$ and $r_{\mathrm{c}}>C$. The capped and uncapped correct decoding exponents agree for $C\le r\le r_{\mathrm{c}}$. For $r>r_{\mathrm{c}}$, the capped exponent is strictly larger. At $r_{\mathrm{c}}$ the first derivative is continuous, whereas the one-sided second derivatives satisfy
\begin{equation}\label{eq:jump_ratio}
 \frac{\mathrm{d}^2E_{\mathrm{ch}}^\Gamma}{\mathrm{d}r^2}(r_{\mathrm{c}}^+)
 =\left[1+\frac{(\alpha_{\mathrm{c}}\log\alpha_{\mathrm{c}}-\alpha_{\mathrm{c}}+1)^2}{(\alpha_{\mathrm{c}}-1)^3}\right]\frac{\mathrm{d}^2E_{\mathrm{ch}}^\Gamma}{\mathrm{d}r^2}(r_{\mathrm{c}}^-).
\end{equation}
\end{proposition}\end{samepage}
\noindent Appendix~\ref{app:activation} gives the proof. For example, when $\Gamma=\mu/2$, we have $\alpha_{\mathrm{c}}=2$. Removing the cap increases the optimal correct decoding probability by an exponential factor precisely for $r>\mu\log 2$.

\emph{Minimum packet rate.} Proposition~\ref{prop:activation} fixes $\Gamma$ and varies $r$. Conversely, for fixed $r>\mu/\mathrm{e}$, the smallest packet rate that preserves the uncapped exponent is $\lambda_\beta$, where $\beta$ maximizes~\eqref{eq:Ech} for the uncapped queue. If $\Gamma\ge\lambda_\beta$, then $C_\beta(\Gamma)=\lambda_\beta$ and $\beta$ remains optimal by~\eqref{eq:activation_saddle_derivative}. Otherwise, substituting $\beta$ into~\eqref{eq:Ech} gives a strictly larger exponent. Since $\lambda_\beta\uparrow\mu$ as $r\to\infty$, $\Gamma=\mu$ suffices at every fixed rate by Theorem~\ref{th:channel_exp}. The uncapped converse follows from~\eqref{eq:uncapped_renyi_identity} and Lemma~\ref{lem:task_bounds}.

\par\allowbreak
\begin{samepage}
\subsection{Error Exponent Below Capacity}\label{sec:reliability}
For $0<r<C$, we use likelihood moments of orders $0<\alpha<1$. Specifically, we extend~\eqref{eq:intro_normalizer} and~\eqref{eq:calpha} to these orders, with $d_\alpha=\min\{\Gamma,\lambda_\alpha\}$ and $r_\alpha=d_\alpha\log(\alpha\mu/d_\alpha)$ as in~\eqref{eq:tilted_information_limit}. The identity~\eqref{eq:renyi_identity} holds since $\mu^\alpha\lambda_\alpha^{1-\alpha}=\alpha\mu$, and Lemma~\ref{lem:matching} applies since $\lambda_\alpha<\alpha\mu$. Section~\ref{sec:superlinear} and Appendix~\ref{app:exponent-proofs} use the same extension. Define the random coding and sphere-packing exponents by
\begin{equation}\label{eq:reliability_bounds}
 E_{\mathrm{r}}^\Gamma(r)=\sup_{1/2\le\alpha<1}\frac{1-\alpha}{\alpha}[C_\alpha(\Gamma)-r],\qquad
 E_{\mathrm{sp}}^\Gamma(r)=\sup_{0<\alpha<1}\frac{1-\alpha}{\alpha}[C_\alpha(\Gamma)-r].
\end{equation}
\end{samepage}\par
\noindent Since feedback allows adaptive injections, we vary the auxiliary service rate with the message and past departures to prove the upper bound $E_{\mathrm{sp}}^\Gamma(r)$ in Theorem~\ref{thm:reliability}. The no-feedback random coding bound $E_{\mathrm r}^\Gamma(r)$ uses Jensen's inequality for $(1-\alpha)/\alpha\le1$. Setting $\alpha=1/2$ in~\eqref{eq:tilted_information_limit} gives the critical rate
\begin{equation}\label{eq:reliability_critical}
 r_{1/2}=d_{1/2}\log\frac{\mu}{2d_{1/2}},\qquad d_{1/2}=\min\{\Gamma,\mu/4\}.
\end{equation}
The bounds in~\eqref{eq:reliability_bounds} first agree at $r_{1/2}$. For $\mu/\mathrm e<\Gamma<\mu$, the cap raises the correct decoding exponent precisely above the cap activation threshold $r_{\mathrm c}>C$ (Proposition~\ref{prop:activation}).

\begin{theorem}[Error Exponent]\label{thm:reliability}
Let $N_T=\lfloor\Gamma T\rfloor$ with fixed $\Gamma>0$, and suppose that $R_T\to r$ with $0<r\le C(\Gamma)$. For either code class, let $P_{\mathrm{e}}^*=1-P_{\mathrm{c}}^*(L_T,T,N_T)$. Then
\begin{equation}\label{eq:error_sandwich}
 E_{\mathrm{r}}^\Gamma(r)\le\liminf_{T\to\infty}\frac{-\log P_{\mathrm{e}}^*}{T}
 \le\limsup_{T\to\infty}\frac{-\log P_{\mathrm{e}}^*}{T}
 \le E_{\mathrm{sp}}^\Gamma(r).
\end{equation}
For $r_{1/2}\le r<C(\Gamma)$, both bounds equal $d_{\alpha_r}(\log\alpha_r-1+1/\alpha_r)$, where $\alpha_r\in(0,1)$ is the unique solution of $r_{\alpha_r}=r$. At $r=C(\Gamma)$ both bounds are zero.
\end{theorem}
\begin{proof}
\leavevmode \emph{Converse with feedback.} We sketch the proof here and give the details in Appendix~\ref{app:reliability}. Fix a feedback code and $0<r'<r$. To make errors likely, we slow service in successive intervals based on the message and past departures. We use the same output law $Q$ for every message to ensure that the decoder succeeds with probability $1/L_T$ under $P_JQ$. In the slower queue, the log likelihood ratio relative to $P_JQ$ is at most $(r+r')T/2$ with high probability. Since $R_T\to r>(r+r')/2$, we have $\mathrm e^{(r+r')T/2}/L_T\to0$, so the auxiliary error probability tends to one. Using $M\le N_T$, we bound the relative entropy of the auxiliary law with respect to the actual law by $TE_{\mathrm{sp}}^\Gamma(r')$. Finally, we apply data processing to the error indicator. Letting $T\to\infty$ and then $r'\uparrow r$ gives the last inequality in~\eqref{eq:error_sandwich}.

\emph{Random coding without feedback.} Fix $1/2\le\alpha<1$. Draw $L$ schedules independently as in Lemma~\ref{lem:matching} with $(v,\lambda)=(\alpha\mu,\lambda_\alpha)$. If the maximum likelihood decoder makes an error on message $j$, some competitor has likelihood at least $w_\mu^{A_j}(y)$. Its term in the sum below is at least $(w_\mu^{A_j}(y))^\alpha$, giving Gallager's bound~\cite{Gallager1965}
\begin{equation}\label{eq:gallager_indicator}
 w_\mu^{A_j}(y)\one\{\widehat J(y)\ne j\}
 \le (w_\mu^{A_j}(y))^\alpha
 \left[\sum_{\ell\ne j}(w_\mu^{A_\ell}(y))^\alpha\right]^{(1-\alpha)/\alpha}.
\end{equation}
For fixed $y$, the sum in~\eqref{eq:gallager_indicator} is independent of $A_j$ and has mean $(L-1)\Eb_A[(w_\mu^A(y))^\alpha]$. Since $0<(1-\alpha)/\alpha\le1$, Jensen's inequality bounds the expected power by the same power of this mean. Averaging over $A_j$ raises the exponent of $\Eb_A[(w_\mu^A(y))^\alpha]$ to $1+(1-\alpha)/\alpha=1/\alpha$. For the random codebook $\mathcal C$, integrating over $y$ yields
\begin{equation}\label{eq:gallager_queue}
 \Eb_{\mathcal C}[P_{\mathrm e}(\mathcal C)]\le (L-1)^{(1-\alpha)/\alpha}
 \int\left(\Eb_A[(w_\mu^A(y))^\alpha]\right)^{1/\alpha}\xi(\mathrm{d}y)
 =\left[(L-1)\mathrm{e}^{-K_{\alpha,T,N}}\right]^{(1-\alpha)/\alpha},
\end{equation}
where the equality follows from~\eqref{eq:renyi_identity} and $\Eb_A[w_{\alpha\mu}^A]=q_{\lambda_\alpha,T,N}$ (Lemma~\ref{lem:matching}). Some deterministic codebook has error at most this average. Using~\eqref{eq:radius_rate_maximum} in Lemma~\ref{lem:resource_asymptotics} and optimizing over $\alpha$ gives the lower bound in~\eqref{eq:error_sandwich}.

\emph{When the bounds agree.} For $0<r<C$, let $\alpha_r$ solve $r_{\alpha_r}=r$. By Appendix~\ref{app:max-order}, the maximizing orders in~\eqref{eq:reliability_bounds} are $\max\{1/2,\alpha_r\}$ and $\alpha_r$, respectively. Since $r_\alpha$ increases strictly, they coincide exactly when $r\ge r_{1/2}$. As $r\uparrow C$, $\alpha_r\uparrow1$. At $r=C$, both objectives approach their supremum of zero as $\alpha\uparrow1$.
\end{proof}

\noindent For $\Gamma\ge\mu/\mathrm e$, $C_\alpha(\Gamma)=\lambda_\alpha$ for $0<\alpha<1$, so we recover the high-rate error exponent in~\cite{Arikan02}. For $0<r<r_{1/2}$, the maximizing orders in the random coding and sphere-packing bounds are $1/2$ and $\alpha_r<1/2$, respectively. In consequence, $E_{\mathrm r}^\Gamma(r)=C_{1/2}(\Gamma)-r<E_{\mathrm{sp}}^\Gamma(r)$. Closing this gap may require sharper bounds on pairwise errors, as in the zero-rate analysis of the uncapped queue by Wagner and Anantharam~\cite{WagnerAnantharam2005}.

\section{Decoding Near Capacity}\label{sec:gaussian}
Recall that $R_T=(\log L_T)/T$. For $N_T=\lfloor\Gamma T\rfloor$ and $R_T\to C(\Gamma)$, the correct decoding exponent vanishes and $P_{\mathrm c}^*$ can have any limit in $[0,1]$. At $v=\mu$ and $\lambda=\Gamma\le\mu/\mathrm e$, the Poisson arrival count in the stationary queue exceeds $N_T$ with probability tending to $1/2$. Hence the truncation bound in Remark~\ref{rem:matching} is too coarse on the Gaussian scale. For the Gaussian lower bound in Theorem~\ref{thm:message_gaussian}, we match $Q_{\mu/\mathrm e,T,N_T}$ exactly by Lemma~\ref{lem:matching} and apply Lemma~\ref{lem:matched_task_code}. The converse controls $M$ on correct decoding (Appendix~\ref{app:message-gaussian}, Step~1).

\par\allowbreak
\begin{samepage}
\subsection{Gaussian Limit and Moderate Deviations}\label{sec:moderate}
For every growing budget, the typical departure count $\kappa_T$ determines both the Gaussian transition scale $\sqrt{\kappa_T}$ in $\log L_T$ and the decay rate of $P_{\mathrm c}^*$ in the moderate deviations regime.

\begin{theorem}[Decoding with a Growing Budget]\label{thm:message_gaussian}
Let $N_T\to\infty$ as $T\to\infty$, allowing $N_T=\infty$. Define the finite-horizon Shannon capacity, typical departure count, and excess of $\log L_T$ over capacity, respectively, by
\begin{equation}\label{eq:message_dispersion}
 K_{1,T}=K_{1,T,N_T}=\log\mathcal Z_{N_T}\!\left(\frac{\mu T}{\mathrm{e}}\right),\qquad
 \kappa_T=\min\!\left\{N_T,\frac{\mu T}{\mathrm{e}}\right\},\qquad
 \Delta_T=\log L_T-K_{1,T}.
\end{equation}
For any sequence of message counts $L_T$, the optimal success probability in either code class satisfies
\begin{equation}\label{eq:message_gaussian}
 P_{\mathrm c}^*(L_T,T,N_T)=\Phi\!\left(-\frac{\Delta_T}{\sqrt{\kappa_T}}\right)+o(1).
\end{equation}
If $\Delta_T/\sqrt{\kappa_T}\to\infty$ and $\Delta_T/\kappa_T\to0$, then
\begin{equation}\label{eq:moderate}
 -\log P_{\mathrm c}^*(L_T,T,N_T)\sim\frac{\Delta_T^2}{2\kappa_T}.
\end{equation}
In both statements, $K_{1,T}$ can be replaced by $\kappa_T\log(\mu T/\kappa_T)$, and $N_T/T$ need not converge.
\end{theorem}
\end{samepage}

\begin{proof}
\emph{Gaussian approximation.} We sketch the proof of~\eqref{eq:message_gaussian} for $\Delta_T=O(\sqrt{\kappa_T})$ and give the details in Appendix~\ref{app:message-gaussian}. Let $H_j=\sum_{i=1}^j(1-\mu X_i)$ and $k=\lfloor\kappa_T\rfloor$. Each summand has mean zero and variance one. Allowing for unfinished service gives $H_{M+1}-1\le S_\mu\le H_M$. Under the matching input, $M/\kappa_T\to1$ in probability by Lemma~\ref{lem:resource_asymptotics}. For feedback codes, a likelihood comparison with $Q_{\mu/\mathrm e,T,N_T}$ on disjoint decoding regions shows that correct decoding with an atypical count has vanishing probability.

By Kolmogorov's maximal inequality, $\Pb\{\mathcal D,\,|S_\mu-H_k|>\varepsilon\sqrt{\kappa_T}\}\to0$ for every $\varepsilon>0$, uniformly over feedback codes. Under the matching input this holds without the correct decoding event $\mathcal D$. The converse and Lemma~\ref{lem:matched_task_code} compare $K_{1,T}+S_\mu$ with $\log L_T-\kappa_T^{1/4}$ and $\log L_T+\kappa_T^{1/4}$, respectively. Both normalized thresholds equal $\Delta_T/\sqrt{\kappa_T}+o(1)$, and hence~\eqref{eq:message_gaussian} follows by the central limit theorem.

\emph{Converse for moderate deviations.} Set $b_T=\Delta_T/\kappa_T$, so $b_T\to0$ and $\sqrt{\kappa_T}\,b_T\to\infty$. We first bound the increase in the radius near order one. For $u\ge z=\mu T/\mathrm e$,~\eqref{eq:count_mean} in Lemma~\ref{lem:resource_asymptotics} gives
\begin{equation}\label{eq:md_radius}
 \frac{\mathrm{d}}{\mathrm{d}u}\log\mathcal Z_{N_T}(u)
 \le\min\!\left\{1,\frac{N_T}{u}\right\}\le\frac{\kappa_T}{z}.
\end{equation}
Since $\log(\lambda_{1+h}/\lambda_1)=1-\log(1+h)/h=h/2+O(h^2)$ as $h\downarrow0$, integrating~\eqref{eq:md_radius} from $z$ to $\lambda_{1+h}T$ gives
\begin{equation}\label{eq:md_radius_increment}
 K_{1+h,T,N_T}-K_{1,T}\le\kappa_T\left(\frac{\lambda_{1+h}}{\lambda_1}-1\right)
 =\kappa_T\left[\frac{h}{2}+O(h^2)\right].
\end{equation}
For small $h>0$,~\eqref{eq:md_radius_increment} and the factor $h/(1+h)$ in~\eqref{eq:joint_event_holder} of Lemma~\ref{lem:task_bounds} suggest maximizing $h(\Delta_T-\kappa_T h/2)$. Its maximizer is $b_T$, so we take $\alpha=1+b_T$ and obtain
\begin{equation}\label{eq:md_converse}
 \frac{-\log P_{\mathrm c}^*}{\kappa_T b_T^2}
 \ge\frac{1}{1+b_T}\left(1-\frac{K_{1+b_T,T,N_T}-K_{1,T}}{\kappa_T b_T}\right)
 \ge\frac{1}{2}+o(1).
\end{equation}

\emph{Achievability without feedback.} Fix $c>1$. As in Theorem~\ref{th:channel_exp}, we first decode at the auxiliary service rate $v=\mu(1+c b_T)$. For $\lambda=\mu/\mathrm e$, Lemma~\ref{lem:matching} gives $Y\sim Q_{\lambda,T,N_T}$. By~\eqref{eq:count_mean} and~\eqref{eq:resource_count} in Lemma~\ref{lem:resource_asymptotics}, the departure count $M$ satisfies $\Eb_{v,\lambda}M\le\kappa_T$ and $M/\kappa_T\to1$ in probability. Since $\Eb_{v,\lambda}S_v^2=\Eb_{v,\lambda}M$ by~\eqref{eq:martingale} and~\eqref{eq:uncapped_score_moments}, Chebyshev's inequality gives, for every $\varepsilon>0$,
\begin{equation}\label{eq:md_score}
 \Pb_{v,\lambda}\{|S_v|>\varepsilon\kappa_T b_T\}
 \le\frac{1}{\varepsilon^2\kappa_T b_T^2}\longrightarrow0.
\end{equation}
In terms of the departure count $M$ and $S_v=M-vB_T$,~\eqref{eq:matched_task_information} and~\eqref{eq:matched_task_cost} become
\begin{align}
 &I_{v,\lambda}-K_{1,T}=M\log(1+c b_T)+S_v,\label{eq:md_information}\\
 &Z_v=M\left[\log(1+c b_T)-\frac{c b_T}{1+c b_T}\right]+\frac{c b_T}{1+c b_T}S_v.\label{eq:md_cost}
\end{align}
In~\eqref{eq:md_information}, the coefficient of $M$ is $c b_T+O(b_T^2)$. In~\eqref{eq:md_cost}, the linear terms in brackets cancel, leaving $c^2b_T^2/2+O(b_T^3)$. By~\eqref{eq:md_score}, $S_v/(\kappa_T b_T)\to0$ in probability. Together with $M/\kappa_T\to1$, this gives
\begin{equation}\label{eq:md_limits}
 \frac{I_{v,\lambda}-K_{1,T}}{\kappa_T b_T}\longrightarrow c,\qquad
  \frac{Z_v}{\kappa_T b_T^2}\longrightarrow\frac{c^2}{2}\quad\text{in probability}.
\end{equation}
For $\gamma=\sqrt{\kappa_T}=o(\Delta_T)$ and $t=\kappa_T b_T^2(c^2/2+\varepsilon)$,~\eqref{eq:md_limits} gives $\Pb_{v,\lambda}\{I_{v,\lambda}>\log L_T+\gamma,\,Z_v\le t\}\to1$ since $c>1$. By~\eqref{eq:matched_task_bound} in Lemma~\ref{lem:matched_task_code}, $P_{\mathrm c,\mathrm{nf}}^*\ge\mathrm e^{-t}/2$ for large $T$. Since $\kappa_T b_T^2\to\infty$, we obtain
\begin{equation}\label{eq:md_achievability}
 \limsup_{T\to\infty}\frac{-\log P_{\mathrm c,\mathrm{nf}}^*}{\kappa_T b_T^2}
 \le\frac{c^2}{2}+\varepsilon.
\end{equation}
Combining~\eqref{eq:md_converse} and~\eqref{eq:md_achievability} and letting $\varepsilon\downarrow0$ and then $c\downarrow1$ proves~\eqref{eq:moderate}.

Finally,~\eqref{eq:radius_rate_maximum} in Lemma~\ref{lem:resource_asymptotics} gives $K_{1,T}=\kappa_T\log(\mu T/\kappa_T)+O(\log\kappa_T)$. The remainder is $o(\sqrt{\kappa_T})$ in~\eqref{eq:message_gaussian} and $o(\Delta_T)$ in~\eqref{eq:moderate}, so the replacement preserves both limits.
\end{proof}

\subsection{Dependence on the Packet Budget}\label{sec:sparse}
\emph{Linear budgets.} The limit $N_T/T\to\Gamma$ determines capacity but need not imply $K_{1,T}=TC(\Gamma)+o(\sqrt T)$. For $N_T=\lfloor\Gamma T\rfloor$ with $\Gamma>0$, let $\delta_T=R_T-C(\Gamma)$ and $V_\Gamma=\min\{\Gamma,\mu/\mathrm e\}$. By~\eqref{eq:radius_rate_maximum} in Lemma~\ref{lem:resource_asymptotics}, $\Delta_T=T\delta_T+O(\log T)$. Since $\kappa_T=TV_\Gamma+O(1)$, Theorem~\ref{thm:message_gaussian} gives
\begin{alignat}{2}
 &P_{\mathrm c}^*\longrightarrow\Phi\!\left(-\frac{s}{\sqrt{V_\Gamma}}\right),
 &&\qquad\text{if }\sqrt T\,\delta_T\to s\in\mathbb R,\label{eq:linear_gaussian}\\
 &\kern-\nulldelimiterspace\frac{-\log P_{\mathrm c}^*}{T\delta_T^2}\longrightarrow\frac{1}{2V_\Gamma},
 &&\qquad\text{if }\delta_T\to0,\quad\sqrt T\,\delta_T\to\infty.\label{eq:linear_moderate}
\end{alignat}
Here $V_\Gamma$ is the dispersion per unit time, and $P_{\mathrm c}^*\to1/2$ if $\log L_T=TC(\Gamma)+o(\sqrt T)$. For $\mu/\mathrm e<\Gamma<\mu$, the cap leaves $C(\Gamma)$ and $V_\Gamma$ unchanged and raises the correct decoding exponent for $r>r_{\mathrm c}$ (Proposition~\ref{prop:activation}).

\begin{samepage}\begin{remark}[Comparison with the Poisson Channel]\label{rem:poisson_dispersion}
For $0<\Gamma<\mu/\mathrm e$, the formulas of Sakai et~al.~\cite{SakaiTanKovacevic2020} for the Poisson channel in Remark~\ref{rem:poisson_saturation} give
\begin{equation}\label{eq:poisson_comparison}
 C_{\mathrm{Pois}}=\Gamma\log\frac{\mu}{\Gamma}=C(\Gamma),\qquad V_{\mathrm{Pois}}=\Gamma\log^2\frac{\mu}{\Gamma}>V_\Gamma=\Gamma.
\end{equation}
The two channels have the same capacity. At a fixed error probability in $(0,1/2)$, the Gaussian backoff from capacity is $\sqrt{V_{\mathrm{Pois}}/V_\Gamma}=\log(\mu/\Gamma)$ times as large for the Poisson channel as for the queue.
\end{remark}\end{samepage}

\begin{remark}[Quadratic Behavior above Capacity]\label{rem:curvature}
The coefficient in~\eqref{eq:linear_moderate} also governs the correct decoding exponent just above capacity. Since $\psi(\alpha)=\alpha\log\alpha-\alpha+1=O((\alpha-1)^2)$ as $\alpha\downarrow1$,~\eqref{eq:activation_derivatives} gives $\mathrm d r_\alpha/\mathrm d\alpha\to V_\Gamma$. Hence $\alpha_{C+\delta}=1+\delta/V_\Gamma+o(\delta)$. By~\eqref{eq:activation_saddle_derivative}, the derivative of $E_{\mathrm{ch}}^\Gamma(C+\delta)$ is $1-1/\alpha_{C+\delta}=\delta/V_\Gamma+o(\delta)$. Integrating from $\delta=0$ gives
\begin{equation}\label{eq:nearcapacity}
 E_{\mathrm{ch}}^\Gamma(C+\delta)=\frac{\delta^2}{2V_\Gamma}+o(\delta^2)
 \qquad(\delta\downarrow0).
\end{equation}
For fixed $r>C$, Theorem~\ref{th:channel_exp} allows an $o(T)$ remainder in $-\log P_{\mathrm c}^*$ that may exceed $T\delta_T^2$. The finite-horizon estimate~\eqref{eq:md_radius_increment} controls the remainder on the scale needed in~\eqref{eq:linear_moderate}.
\end{remark}

\emph{Sublinear budgets.} Let $n=N_T\to\infty$ with $n=o(T)$. Then $\kappa_T=n$ eventually and $K_{1,T}=o(T)$ by~\eqref{eq:radius_rate_maximum} in Lemma~\ref{lem:resource_asymptotics}. Hence~\eqref{eq:message_gaussian} in Theorem~\ref{thm:message_gaussian} gives $P_{\mathrm c}^*\to0$ at every fixed positive rate. To locate the transition in $\log L_T$, set $z=\mu T/\mathrm e$. For $z>n$, the ratio of each term in $\mathcal Z_n(z)$ to the next is at most $n/z$. Thus $1\le\mathcal Z_n(z)/(z^n/n!)\le(1-n/z)^{-1}$. Stirling's formula gives
\begin{equation}\label{eq:sparse_center}
 K_{1,T}=n\log\frac{\mu T}{n}-\frac{1}{2}\log(2\pi n)+O\!\left(\frac{1}{n}+\frac{n}{T}\right).
\end{equation}
In particular, $\log L_T=n\log(\mu T/n)+s\sqrt n+o(\sqrt n)$ gives $P_{\mathrm c}^*\to\Phi(-s)$. In the moderate-deviations regime of~\eqref{eq:moderate}, $-\log P_{\mathrm c}^*\sim\Delta_T^2/(2n)$.

\emph{Fixed budgets.} For fixed $N_T=N\ge1$, the transition occurs at $L_T$ of order $T^N$. If $L_T=o(T^N)$, Corollary~\ref{lem:sparse_interface} gives $P_{\mathrm c}^*\to1$ since $K_{1,T}=N\log T+O(1)$. If $T^N=o(L_T)$, the largest admissible $J_0$ in Proposition~\ref{prop:envelope} satisfies $J_0/T\to\infty$, so $P_{\mathrm c}^*\sim(\mu T)^N/(N!L_T)$. For $L_T/T^N\to\ell\in(0,\infty)$, Proposition~\ref{prop:one_packet} gives $P_{\mathrm c}^*\to1-\mathrm e^{-\mu/\ell}$ when $N=1$. The bounds in Proposition~\ref{prop:envelope} leave the limit undetermined for $N\ge2$.

\subsection[Superlinear Budgets and the Uncapped Queue]{Superlinear Budgets and the Uncapped Queue}\label{sec:superlinear}
If $N_T/T\to\infty$, then $\kappa_T=\mu T/\mathrm e$ eventually, so Theorem~\ref{thm:message_gaussian} gives~\eqref{eq:linear_gaussian} and~\eqref{eq:linear_moderate} with $\delta_T=R_T-\mu/\mathrm e$ and $V_\infty=\mu/\mathrm e$. Comparing the capped and uncapped queues uniformly over all $L_T$ requires a separate argument. The additive $o(1)$ error in~\eqref{eq:message_gaussian} can exceed the probability of success or error. We therefore bound the relative change in both probabilities when we stop an uncapped code after $N_T$ injections.

\begin{corollary}[Loss from Truncation]\label{cor:superlinear}
For each finite $N\ge0$, let $p_{T,N}=\Pb\{\Pois(\mu T)>N\}$. With or without departure feedback,
\begin{equation}\label{eq:truncation_loss}
 0\le P_{\mathrm c}^*(L,T,\infty)-P_{\mathrm c}^*(L,T,N)
 \le\min\!\left\{1,\frac{\mathrm{e}^{\mu T}}{L}\right\}p_{T,N}.
\end{equation}
If $N_T/T\to\infty$, then
\begin{equation}\label{eq:superlinear_ratios}
 \frac{P_{\mathrm c}^*(L_T,T,N_T)}{P_{\mathrm c}^*(L_T,T,\infty)}\to1
 \quad(L_T\ge1),\qquad
 \frac{P_{\mathrm e}^*(L_T,T,N_T)}{P_{\mathrm e}^*(L_T,T,\infty)}\to1
 \quad(L_T\ge2).
\end{equation}
For any fixed $a>0$ and all sufficiently large $T$, both ratios differ from one by at most $\mathrm{e}^{-aT}$, uniformly over the indicated numbers of messages.
\end{corollary}
\begin{proof}
\emph{Effect of stopping after $N$ injections.} Perform two coupled transmissions of the same message using an arbitrary uncapped code and the same seeds, decoder, and service times. In the capped queue, we only allow the first $N$ injections. By causality and FIFO service, the first $\min\{M,N\}$ departures occur at the same times, where $M$ is the uncapped count. Thus truncation can cost a correct decision only on $\{\widehat J=J,M>N\}$ in the uncapped queue. Since $M>N$ requires $\sum_{i=1}^{N+1}X_i\le T$, we have $\Pb\{M>N\}\le p_{T,N}$.

For large $L$, we can improve this bound by counting only correct decisions. Fix the seeds. The decoding regions are disjoint, and the density of $m$ departures is at most $\mu^m$ by~\eqref{eq:likelihood_envelope}. Integrating over the ordered departure times gives
\begin{equation}\label{eq:truncation_tail}
 \Pb\{\widehat J=J,M>N\}
 \le\frac{1}{L}\sum_{m=N+1}^{\infty}\frac{(\mu T)^m}{m!}
 =\frac{\mathrm{e}^{\mu T}}{L}p_{T,N}.
\end{equation}
To obtain~\eqref{eq:truncation_loss}, take the smaller of the two bounds, average over the seeds, and take the supremum over uncapped codes. The lower bound holds since every capped code is admissible without the cap.

\emph{Relative loss.} Uniform guessing gives $P_{\mathrm c}^*(L,T,\infty)\ge1/L$. On the event $\{X_1>T\}$, no message produces a departure, so $P_{\mathrm e}^*(L,T,\infty)\ge(1-1/L)\mathrm e^{-\mu T}$. Dividing~\eqref{eq:truncation_loss} by these lower bounds shows that the ratios in~\eqref{eq:superlinear_ratios} differ from one by at most $\mathrm e^{\mu T}p_{T,N_T}$ and $2\mathrm e^{\mu T}p_{T,N_T}$, respectively. For $N+1>\mu T$, Markov's inequality applied to $\mathrm e^{sX}$ with $X\sim\Pois(\mu T)$ and $s=\log((N+1)/(\mu T))$ gives
\begin{equation}\label{eq:truncation_poisson}
 \mathrm{e}^{\mu T}p_{T,N}
 \le\exp\!\left\{-(N+1)\log\frac{N+1}{\mathrm{e}\mu T}\right\}.
\end{equation}
When $N_T/T\to\infty$, the logarithm of the right-hand side divided by $T$ tends to $-\infty$ along all finite budgets. For $N_T=\infty$, both ratios equal one.
\end{proof}

\noindent \emph{Decoding exponents.} By Section~\ref{sec:cap-consequences}, $\Gamma=\mu$ preserves the uncapped correct decoding exponent at every fixed rate. To compare both probabilities uniformly in $L_T$, take $N_T=\lfloor\Gamma T\rfloor$ with $\Gamma>\mathrm e\mu$. Then~\eqref{eq:truncation_poisson} gives $\mathrm e^{\mu T}p_{T,N_T}\to0$, so~\eqref{eq:superlinear_ratios} holds for this linear budget as well. Taking logarithms transfers the exponent bounds to superlinear budgets and the uncapped queue. Since $C_\alpha(\Gamma)=\lambda_\alpha$, Theorem~\ref{th:channel_exp} gives $E_{\mathrm{ch}}^\infty(r)$ above capacity, and Theorem~\ref{thm:reliability} gives~\eqref{eq:error_sandwich} below capacity with $C_\alpha(\Gamma)=\lambda_\alpha$ in~\eqref{eq:reliability_bounds}. These bounds coincide for $(\mu/4)\log 2\le r\le\mu/\mathrm e$ and differ for $0<r<(\mu/4)\log 2$.

\section{Conclusion}\label{sec:conclusion}
For an exponential queue with a hard packet budget, we determined the Shannon and R\'enyi information radii at a given deadline and constructed input distributions that achieve the corresponding capacities without feedback. With a budget of $\Gamma$ packets per unit time, i.e., $N_T=\lfloor\Gamma T\rfloor$, capacity saturates at $\Gamma=\mu/\mathrm{e}$. For $\mu/\mathrm{e}<\Gamma<\mu$, removing the budget leaves capacity and dispersion unchanged but increases the optimal correct decoding probability by an exponential factor above $r_{\mathrm c}$. Below capacity, the random coding and sphere-packing bounds coincide from the critical rate to capacity. For any growing budget, the optimal correct decoding probability tends to $1/2$ when $\log L_T=K_{1,T}+o(\sqrt{\kappa_T})$, where $\kappa_T=\min\{N_T,\mu T/\mathrm{e}\}$. The same $\kappa_T$ governs moderate deviations above the finite-horizon Shannon capacity. If $N_T/T\to\infty$, the relative loss in optimal correct decoding probability compared with the uncapped queue decays faster than $\mathrm{e}^{-aT}$ for every fixed $a>0$.

For future work, we are interested in remote reconstruction over a timing channel. Suppose that the transmitter observes a noisy version of a source and the receiver must reconstruct the source within a prescribed distortion by the deadline. A finer description can reduce distortion if decoded correctly, but gives the receiver more descriptions to distinguish. We would like to determine how the transmitter should describe its observation under a hard packet budget and whether departure feedback can improve the probability of meeting the distortion requirement.

\appendix
\renewcommand{\baselinestretch}{1.15}\selectfont
\setlength{\abovedisplayskip}{5pt plus 1pt minus 2pt}\setlength{\belowdisplayskip}{5pt plus 1pt minus 2pt}
\section*{Appendices}
\section{Proofs for the Capped Radii}\label{app:capped}
We use the departure law to characterize optimal inputs at a fixed deadline and to analyze the information radius as the deadline grows.

\subsection{Sibson Information Upper Bound}\label{app:sibson}

To derive~\eqref{eq:renyi_deficit} in Section~\ref{sec:information_bound}, we minimize over the output law $Q_Y$. The same decomposition establishes uniqueness of the R\'enyi center in Theorem~\ref{th:feedback_radii}. Recall that for $\alpha>1$ and $U\sim P$, the Sibson information $\mathrm{I}_\alpha^{\mathrm{S}}(U;Y)$ is the infimum over all output distributions $Q_Y$ of the order-$\alpha$ R\'enyi divergence from the joint distribution $P_{U,Y}$ to the product distribution $P_UQ_Y$. Let $q$ denote the density of the absolutely continuous part of $Q_Y$ with respect to $\xi$. The singular part of $Q_Y$ is supported on a $\xi$-null set, which has probability zero under every $W_\mu^\pi$. Hence, only $q$ enters the integral below, and $\int q\,\mathrm{d}\xi\le1$. Integrating first over $\pi$ and applying~\eqref{eq:renyi_identity}, we have
\begin{align}
 \KL_\alpha(P_{U,Y}\Vert P_UQ_Y)
 &=\frac{1}{\alpha-1}\log\int\left[\int (w_\mu^\pi)^\alpha\,P(\mathrm{d}\pi)\right] q^{1-\alpha}\,\mathrm{d}\xi\notag\\
 &=K_\alpha+\frac{1}{\alpha-1}\log\int p_{\alpha\mu}\,q_\alpha^{\alpha-1}q^{1-\alpha}\,\mathrm{d}\xi.
 \label{eq:radii_sibson_decomposition}
\end{align}
We take the integrand in the last line to be zero wherever $p_{\alpha\mu}=0$. If the divergence is finite, then $q>0$ almost surely under $PW_{\alpha\mu}$. Applying H\"older's inequality to $(p_{\alpha\mu}q_\alpha^{\alpha-1}q^{1-\alpha})^{1/\alpha}$ and $q^{1-1/\alpha}$ on the event $\{q>0\}$ gives
\begin{equation}\label{eq:radii_renyi_affinity}
 \left(\int p_{\alpha\mu}^{\frac{1}{\alpha}} q_\alpha^{1-\frac{1}{\alpha}}\,\mathrm{d}\xi\right)^\alpha
 \le \left(\int p_{\alpha\mu}\,q_\alpha^{\alpha-1}q^{1-\alpha}\,\mathrm{d}\xi\right)\left(\int q\,\mathrm{d}\xi\right)^{\alpha-1}.
\end{equation}
Since $\int q\,\mathrm{d}\xi\le1$, the left-hand side of~\eqref{eq:radii_renyi_affinity} is a lower bound on the last integral in~\eqref{eq:radii_sibson_decomposition}. We achieve this bound by choosing $Q_Y$ with density proportional to $p_{\alpha\mu}^{1/\alpha}q_\alpha^{1-1/\alpha}$. The integral of this product is positive since $q_\alpha>0$. By H\"older's inequality, it is at most one, with equality if and only if $p_{\alpha\mu}=q_\alpha$ $\xi$-almost everywhere. Recall the definition of R\'enyi divergence in Section~\ref{sec:information_bound}. At order $1/\alpha$, the logarithm of the left-hand side of~\eqref{eq:radii_renyi_affinity} is $-(\alpha-1)\KL_{1/\alpha}(PW_{\alpha\mu}\Vert Q_\alpha)$. Substituting into~\eqref{eq:radii_sibson_decomposition} gives~\eqref{eq:renyi_deficit}.

\subsection{Optimal Inputs at Different Orders}\label{app:jointinput}
We prove Remark~\ref{rem:jointinput} by comparing the probabilities of an injection at time zero and then bounding the loss from mixing the two input laws.

\emph{1) Finite deadline.} Fix $\alpha>1$, $T>0$, and $1\le N<\infty$. Before the first injection there are no departures. Hence, even with feedback, the first injection time $a_1$ depends only on $U$, is independent of the first service time, and has the same distribution at both service rates for a fixed input. If no packet is injected, set $a_1=\infty$ and $[t-a_1]_+=0$. For departures with distribution $Q_{\lambda,T,N}$ at service rate $v$, the probability of a departure by $t$, $0<t\le T$, satisfies
\begin{equation}\label{eq:firstdeparture}
 \Eb[1-\mathrm{e}^{-v[t-a_1]_+}]
 =1-\frac{\mathcal Z_N(\lambda(T-t))}{\mathcal Z_N(\lambda T)}.
\end{equation}
The left-hand side follows by conditioning on $a_1$. On the right, the ratio is the probability that all Poisson points lie in $(t,T]$ given at most $N$ points in $[0,T]$. Divide by $t$ and let $t\downarrow0$. The integrand on the left is bounded by $v$ and converges to $v\one\{a_1=0\}$. Applying dominated convergence on the left and using $\mathrm{d}\mathcal Z_N(z)/\mathrm{d}z=\mathcal Z_{N-1}(z)$ on the right gives
\begin{equation}\label{eq:initialinjection}
 \Pb\{a_1=0\}=\frac{\lambda}{v}
 \frac{\mathcal Z_{N-1}(\lambda T)}{\mathcal Z_N(\lambda T)}.
\end{equation}
By~\eqref{eq:shannon_deficit} and~\eqref{eq:renyi_deficit}, the required pairs $(v,\lambda)$ are $(\mu,\mu/\mathrm{e})$ for Shannon capacity and $(\alpha\mu,\lambda_\alpha)$ for Sibson capacity. Since $(\alpha-1)/\alpha<\log\alpha<\alpha-1$, we have $\lambda_\alpha>\mu/\mathrm{e}$ and $\lambda_\alpha/(\alpha\mu)<1/\mathrm{e}$. Also, $\mathcal Z_{N-1}(z)/\mathcal Z_N(z)=1-z^N/(N!\mathcal Z_N(z))$ decreases strictly with $z>0$ since $\mathcal Z_N(z)/z^N$ does. Hence, both factors in~\eqref{eq:initialinjection} are smaller for Sibson capacity, and no input distribution achieves both capacities. For $N=\infty$, the ratio in~\eqref{eq:firstdeparture} reduces to $\mathrm{e}^{-\lambda t}$, so that $\Pb\{a_1=0\}=\lambda/v$ and the strict inequality still holds.

\emph{2) Growing deadline.} Let $P_1^*$ and $P_\alpha^*$ be the optimal schedule distributions for the same $N_T$ (see Appendix~\ref{app:uncapped-proof} if $N_T=\infty$). Draw the entire schedule from $P_\alpha^*$ with probability $\theta$ and from $P_1^*$ otherwise, where $0<\theta<1$. Then $U\sim P_\theta=(1-\theta)P_1^*+\theta P_\alpha^*$ and the budget holds on every realization. We show that
\begin{equation}\label{eq:mixloss}
 0\le K_1-\mathrm{I}(U;Y)\le\theta K_1,\qquad
 0\le K_\alpha-\mathrm{I}_\alpha^{\mathrm{S}}(U;Y)
 \le\frac{\log\!\left(\frac{1}{\theta}\right)}{\alpha-1}.
\end{equation}
The first bound follows from concavity of mutual information in the input distribution. For the second, recall that $P_\alpha^*W_{\alpha\mu}=Q_\alpha$. Hence, for $P=P_\theta$, we have $p_{\alpha\mu}\ge\theta q_\alpha$. The integral defining $\KL_{1/\alpha}(P_\theta W_{\alpha\mu}\Vert Q_\alpha)$ is therefore at least $\theta^{1/\alpha}$. Since $1/\alpha-1<0$,~\eqref{eq:renyi_deficit} gives the second bound in~\eqref{eq:mixloss}. Choose $\theta=1/(1+\mu T)$. Since $K_1\le\mu T/\mathrm{e}$, the losses in mutual information and Sibson information are at most $1/\mathrm{e}$ and $\log(1+\mu T)/(\alpha-1)$, respectively. Both losses per unit time vanish as $T\to\infty$ for any budget sequence.

\subsection{Radius and Departure Count}\label{app:count}
We prove Lemma~\ref{lem:resource_asymptotics}. Section~\ref{sec:asymptotic-radii} uses the limits of the radius and departure count per unit time. Appendix~\ref{app:message-gaussian} uses~\eqref{eq:resource_count} to bound the probability of correct decoding with an atypical count. For finite $N$, summing $jz^j/j!$ over $1\le j\le N$ gives $z\mathcal Z_{N-1}(z)$. Hence, $\Eb M=z\mathcal Z_{N-1}(z)/\mathcal Z_N(z)\le z$. Since $M\le N$ and $\mathrm{d}\mathcal Z_N(z)/\mathrm{d}z=\mathcal Z_{N-1}(z)$, we obtain~\eqref{eq:count_mean}. For $N=\infty$, $\Eb M=z$.

Suppose first that $N\le z$. The largest term in $\mathcal Z_N(z)$ is $z^N/N!$, so that $z^N/N!\le\mathcal Z_N(z)\le(N+1)z^N/N!$. Taking logarithms and applying Stirling's formula gives~\eqref{eq:radius_rate_maximum}. Since $\kappa=N$, we need only bound the lower tail. For $1\le m\le N$, applying~\eqref{eq:count_mean} at each budget $j$ gives
\begin{equation}\label{eq:count_shortfall}
 \Pb\{M\le N-m\}=\prod_{j=N-m+1}^{N}\frac{\mathcal Z_{j-1}(z)}{\mathcal Z_j(z)}
 \le\prod_{i=0}^{m-1}\frac{N-i}{z}
 \le\exp\!\left(-\frac{m(m-1)}{2N}\right).
\end{equation}
Here we have used $(N-i)/z\le1-i/N\le\mathrm{e}^{-i/N}$. If $0<\varepsilon<1$, choose $m=\lceil\varepsilon N\rceil$. The event in~\eqref{eq:resource_count} implies $M\le N-m$, and $m(m-1)/(2N)\ge\varepsilon^2N/4$ for $N\ge2/\varepsilon$. This proves~\eqref{eq:resource_count}. If $\varepsilon\ge1$, the event is empty.

Suppose next that $N>z$. By the central limit theorem, $\Pb\{X\le N\}\ge\Pb\{X\le\lfloor z\rfloor\}\ge1/3$ for sufficiently large $z$. Since $\mathcal Z_N(z)=\mathrm{e}^z\Pb\{X\le N\}$, we obtain~\eqref{eq:radius_rate_maximum}. To bound the two tails, note that $\Eb\mathrm{e}^{t(X-z)}=\exp\{z(\mathrm{e}^t-1-t)\}$. Choose $t>0$ sufficiently small that $\mathrm{e}^{\pm t}-1\mp t\le\varepsilon t/2$ for both signs. Applying Markov's inequality to $\mathrm{e}^{\pm t(X-z)}$ bounds each tail at distance $\varepsilon z$ by $\mathrm{e}^{-\varepsilon tz/2}$. Conditioning on $X\le N$ increases the bound by at most a factor of three. Hence, the probability in~\eqref{eq:resource_count} is at most $6\mathrm{e}^{-\varepsilon tz/2}$ uniformly over $N>z$.

Finally, for $0<\varepsilon<1$, we have $(1-\varepsilon)\Pb\{M\ge(1-\varepsilon)\kappa\}\le\Eb M/\kappa\le1$. Letting $\kappa\to\infty$ in~\eqref{eq:resource_count} and then letting $\varepsilon\downarrow0$ gives $\Eb M/\kappa\to1$.

\section{Uncapped Policies and Radii}\label{app:uncapped-proof}
To prove the uncapped radius formulas~\eqref{eq:uncapped_radii} in Section~\ref{sec:uncapped}, we first show that a feedback policy making finitely many injections almost surely at $\mu$ retains this property at each auxiliary rate.

\emph{Changing the service rate.} Fix $v>0$. Stop the transmitter after $n$ injections, splitting a batch if necessary. At rate $v$, let $\mathsf P_v^{(n)}$ be the joint law of the policy index and the resulting departures. Use the same index and service times for all $n$ at each rate. By causality, truncation preserves the event $\mathcal A_n$ that the $n$th injection occurs by $T$. Section~\ref{sec:timing-model} assumes that $A^\pi(T)<\infty$ almost surely at rate $\mu$, so $\mathsf P_\mu^{(n)}(\mathcal A_n)=\Pb_\mu\{A^\pi(T)\ge n\}\downarrow\Pb_\mu\{A^\pi(T)=\infty\}=0$.

Let $M$ and $B$ denote the number of departures and the busy time in the truncated queue. By~\eqref{eq:likelihood}, the likelihood ratio is $\Lambda_n=\mathrm{d}\mathsf P_v^{(n)}/\mathrm{d}\mathsf P_\mu^{(n)}=(v/\mu)^M\mathrm{e}^{-(v-\mu)B}$. Squaring this ratio and identifying the likelihood at service rate $v^2/\mu$, we obtain
\begin{equation}\label{eq:uncapped_rate_admissibility}
 \Eb_\mu^{(n)}\Lambda_n^2
 =\Eb_{v^2/\mu}^{(n)}\exp\!\left(\frac{(v-\mu)^2}{\mu}B\right)
 \le\exp\!\left(\frac{(v-\mu)^2}{\mu}T\right).
\end{equation}
Since~\eqref{eq:uncapped_rate_admissibility} is uniform in $n$, the Cauchy--Schwarz inequality gives $\mathsf P_v^{(n)}(\mathcal A_n)\le(\Eb_\mu^{(n)}\Lambda_n^2)^{1/2}\mathsf P_\mu^{(n)}(\mathcal A_n)^{1/2}\to0$. The events $\mathcal A_n$ decrease with $n$, so almost surely there is an $n$ for which fewer than $n$ packets are injected by $T$. All larger caps then give the same injections and departures, defining the uncapped queue at rate $v$.

\emph{Likelihood and attainment.} Whenever policy $\pi$ prescribes fewer than $n$ injections, the truncated and uncapped queues give the same departure sequence. These events increase to an event of probability one at each rate. Thus, with the feasibility convention in Section~\ref{sec:uncapped},~\eqref{eq:likelihood} gives~\eqref{eq:uncapped_shannon_identity} and~\eqref{eq:uncapped_renyi_identity}. For $0<a\le v\le b<\infty$ and $m$ departures, the first two density derivatives in $v$ are bounded in absolute value by a constant times $(1+m^2)b^m$. Since $\sum_{m\ge0}(1+m^2)(bT)^m/m!<\infty$, differentiating under the integral as in~\eqref{eq:martingale} gives
\begin{equation}\label{eq:uncapped_score_moments}
 \Eb_v S_v^\pi=0,\qquad \Eb_v[(S_v^\pi)^2]=\Eb_v M\le vT.
\end{equation}
Taking the expectation in~\eqref{eq:uncapped_shannon_identity} and integrating~\eqref{eq:uncapped_renyi_identity} give the divergence identities of Section~\ref{sec:information_bound} with $K_{\alpha,T,\infty}=\lambda_\alpha T$. For $0<\lambda<v$, the stationary input in the proof of Lemma~\ref{lem:matching} gives Poisson departures of rate $\lambda$ by Burke's theorem~\cite{Burke1956}. Choosing $(v,\lambda)=(\mu,\mu/\mathrm{e})$ for Shannon capacity and $(\alpha\mu,\lambda_\alpha)$ for Sibson capacity proves attainment and identifies the centers as in Theorem~\ref{th:feedback_radii}.

\section[Proofs for the Decoding Exponents]{Proofs for the Decoding Exponents}\label{app:exponent-proofs}
We give the calculations for the decoding exponents in Section~\ref{sec:exponents} and prove the sphere-packing bound for feedback codes.

\subsection[Maximizing Order]{Maximizing Order}\label{app:max-order}
The correct decoding exponent in Theorem~\ref{th:channel_exp} and the sphere-packing bound in Theorem~\ref{thm:reliability} both require maximizing $f_r(\alpha)=(1-1/\alpha)[r-C_\alpha(\Gamma)]$. We use $\alpha>1$ in~\eqref{eq:Ech} and $0<\alpha<1$ in~\eqref{eq:reliability_bounds}. Let~\mbox{$\psi(\alpha)=\alpha\log\alpha-\alpha+1$}. Since $\psi(1)=\psi'(1)=0$ and $\psi''(\alpha)=1/\alpha>0$, we have $\psi(\alpha)>0$ for $\alpha>0$, $\alpha\ne1$. Differentiating $\lambda_\alpha$ and $r_\alpha=d_\alpha\log(\alpha\mu/d_\alpha)$, where $d_\alpha=\min\{\Gamma,\lambda_\alpha\}$, gives
\begin{equation}\label{eq:activation_derivatives}
 \frac{\mathrm{d}\log\lambda_\alpha}{\mathrm{d}\alpha}=\frac{\psi(\alpha)}{\alpha(\alpha-1)^2},\qquad
 \frac{\mathrm{d}r_\alpha}{\mathrm{d}\alpha}=\begin{cases}
 \displaystyle\frac{\lambda_\alpha}{\alpha}\left(1+\frac{\psi(\alpha)^2}{(\alpha-1)^3}\right),&\lambda_\alpha<\Gamma,\\[1mm]
 \displaystyle\frac{\Gamma}{\alpha},&\lambda_\alpha>\Gamma.
 \end{cases}
\end{equation}
For $\alpha>1$ both expressions for $\mathrm{d}r_\alpha/\mathrm{d}\alpha$ are positive. For $0<\alpha<1$, the inequality $\log\alpha<\alpha-1$ gives $0<\psi(\alpha)<(1-\alpha)^2$. Thus, $1-\psi(\alpha)^2/(1-\alpha)^3>0$ in this range as well. Since $r_\alpha$ is continuous at $\lambda_\alpha=\Gamma$, it increases strictly from zero to $C$ on $(0,1)$ and from $C$ to infinity on $(1,\infty)$.

Differentiating~\eqref{eq:calpha} gives $\mathrm{d}C_\alpha(\Gamma)/\mathrm{d}\alpha=d_\alpha\,\mathrm{d}\log\lambda_\alpha/\mathrm{d}\alpha$ both for $\lambda_\alpha<\Gamma$ and for $\lambda_\alpha>\Gamma$. The one-sided derivatives agree at $\lambda_\alpha=\Gamma$. By~\eqref{eq:activation_derivatives}, $\alpha(\alpha-1)\,\mathrm{d}C_\alpha(\Gamma)/\mathrm{d}\alpha=d_\alpha\psi(\alpha)/(\alpha-1)=r_\alpha-C_\alpha(\Gamma)$. Hence,
\begin{equation}\label{eq:activation_saddle_derivative}
 \frac{\mathrm{d}f_r(\alpha)}{\mathrm{d}\alpha}
 =\frac{r-C_\alpha(\Gamma)}{\alpha^2}-\frac{\alpha-1}{\alpha}\frac{\mathrm{d}C_\alpha(\Gamma)}{\mathrm{d}\alpha}
 =\frac{r-r_\alpha}{\alpha^2}.
\end{equation}
For $r>C$, the derivative changes sign from positive to negative at the unique order $\alpha_r>1$ satisfying $r_{\alpha_r}=r$. Substituting $\alpha_r$ into $f_r$ and using~\eqref{eq:tilted_cost_limit}, we obtain
\begin{equation}\label{eq:exponent_saddle_value}
 E_{\mathrm{ch}}^\Gamma(r)=f_r(\alpha_r)
 =d_{\alpha_r}\left(\log\alpha_r-1+\frac{1}{\alpha_r}\right)
 =\ell_{\alpha_r}.
\end{equation}
In particular, when $d_{\alpha_r}=\Gamma$, solving $r=r_{\alpha_r}$ yields $\alpha_r=(\Gamma/\mu)\mathrm{e}^{r/\Gamma}$. Substituting this value into~\eqref{eq:exponent_saddle_value} gives~\eqref{eq:binding_channel_exponent}.

For $0<r<C$, the same sign change occurs at the unique $\alpha_r\in(0,1)$ with $r_{\alpha_r}=r$. Substituting into $f_r$ gives $E_{\mathrm{sp}}^\Gamma(r)=d_{\alpha_r}(\log\alpha_r-1+1/\alpha_r)$. Restricting the order to $[1/2,1)$ replaces the maximizing order by $\max\{1/2,\alpha_r\}$.

\subsection[Proof of the Cap Activation Threshold]{Proof of the Cap Activation Threshold}\label{app:activation}
For $\mu/\mathrm{e}<\Gamma<\mu$, we prove Proposition~\ref{prop:activation} by finding when $d_{\alpha_r}$ first reaches $\Gamma$. We then compute the one-sided second derivatives in~\eqref{eq:jump_ratio}.

\emph{Step 1. Effect of the packet budget.} By~\eqref{eq:activation_derivatives}, $\lambda_\alpha$ increases continuously from $\mu/\mathrm{e}$ to $\mu$. Thus, there exists a unique $\alpha_{\mathrm{c}}>1$ such that $\lambda_{\alpha_{\mathrm{c}}}=\Gamma$. Since $r_\alpha$ increases strictly from $C$, we have $r_{\mathrm{c}}=r_{\alpha_{\mathrm{c}}}>C$. For $C<r\le r_{\mathrm{c}}$, we have $\alpha_r\le\alpha_{\mathrm{c}}$. For all orders up to $\alpha_r$, $C_\alpha(\Gamma)=\lambda_\alpha$, and~\eqref{eq:activation_saddle_derivative} gives the same maximizing order for the two queues. Their exponents therefore agree. At $r=C$, both exponents vanish. Now suppose that $r>r_{\mathrm{c}}$, and let $\beta>\alpha_{\mathrm{c}}$ be the maximizing order for the uncapped queue. Substituting this order into~\eqref{eq:Ech} and noting that $C_\beta(\Gamma)<\lambda_\beta$, we obtain
\begin{equation}\label{eq:activation_strict_comparison}
 E_{\mathrm{ch}}^{\Gamma}(r)
 \ge\left(1-\frac{1}{\beta}\right)[r-C_\beta(\Gamma)]
 >\left(1-\frac{1}{\beta}\right)[r-\lambda_\beta]
 =E_{\mathrm{ch}}^{\infty}(r).
\end{equation}

\emph{Step 2. Second derivative at the threshold.} Since $r_\alpha$ is continuous and strictly increasing, its inverse $\alpha_r$ is continuous at $r_{\mathrm{c}}$. For $r>C$ and $r\ne r_{\mathrm{c}}$, differentiate $E_{\mathrm{ch}}^\Gamma(r)=f_r(\alpha_r)$. The term involving the derivative of $\alpha_r$ vanishes by~\eqref{eq:activation_saddle_derivative}, giving
\begin{equation}\label{eq:activation_exponent_derivatives}
 \frac{\mathrm{d}E_{\mathrm{ch}}^\Gamma}{\mathrm{d}r}(r)=1-\frac{1}{\alpha_r},\qquad
 \frac{\mathrm{d}^2E_{\mathrm{ch}}^\Gamma}{\mathrm{d}r^2}(r)=\frac{1}{\alpha_r^2}\frac{\mathrm{d}\alpha_r}{\mathrm{d}r}
 \quad(r>C,\ r\ne r_{\mathrm{c}}).
\end{equation}
Since $\alpha_r\to\alpha_{\mathrm{c}}$ from either side, the first derivative is continuous at $r_{\mathrm{c}}$. To evaluate the second derivative, take the reciprocal of $\mathrm{d}r_\alpha/\mathrm{d}\alpha$ at $\alpha=\alpha_r$ to obtain $\mathrm{d}\alpha_r/\mathrm{d}r$. Substituting~\eqref{eq:activation_derivatives} and $\lambda_{\alpha_{\mathrm{c}}}=\Gamma$ gives
\begin{equation}\label{eq:activation_one_sided_curvatures}
 \frac{\mathrm{d}^2E_{\mathrm{ch}}^\Gamma}{\mathrm{d}r^2}(r_{\mathrm{c}}^-)
 =\frac{1}{\alpha_{\mathrm{c}}\Gamma\left[1+\frac{\psi(\alpha_{\mathrm{c}})^2}{(\alpha_{\mathrm{c}}-1)^3}\right]},
 \qquad
 \frac{\mathrm{d}^2E_{\mathrm{ch}}^\Gamma}{\mathrm{d}r^2}(r_{\mathrm{c}}^+)=\frac{1}{\alpha_{\mathrm{c}}\Gamma}.
\end{equation}
Taking the ratio of the two expressions gives~\eqref{eq:jump_ratio}. Since $\psi(\alpha_{\mathrm{c}})>0$, the ratio is strictly larger than one.

\renewcommand{\baselinestretch}{1.2}\selectfont
\subsection[Converse for the Error Exponent]{Converse for the Error Exponent}\label{app:reliability}
We adapt Augustin's subblock argument~\cite{NakibogluFeedback2019} to prove the last inequality in~\eqref{eq:error_sandwich} of Theorem~\ref{thm:reliability}. Fix a feedback code and $0<r'<r$. We make errors likely in a slower queue and bound the cost of returning to rate $\mu$. For almost every realization of the seeds, all message policies are admissible. Fix such a realization and stop after $N_T$ injections on every history, which preserves the law at $\mu$.

\emph{Step 1. Using the packet budget.} Split $[0,T]$ into $k=\lceil\sqrt T\rceil$ intervals of length $h=T/k$. Under a common output law $Q$, draw the counts $(m_1,\ldots,m_k)$ uniformly over nonnegative integer vectors with sum at most $N_T$, then draw and order independent uniform times in each interval. Given $m$ departures, their times have density $m!/h^m$. At rate $v=\alpha\mu$, $0<\alpha\le1$,~\eqref{eq:likelihood} gives $w_v=v^m\mathrm e^{-vB}$ for a feasible path with busy time $B$. Write $v=\lambda_\alpha\mathrm e^{\theta_\alpha}$ with $\theta_\alpha=\log(v/\lambda_\alpha)$. For any $\nu\ge0$, the inequality $x^m/m!\le\mathrm e^x$ gives
\begin{equation}\label{eq:sp_price}
 \log\frac{(\lambda_\alpha h)^m}{m!}=\nu m+\log\frac{(\mathrm e^{-\nu}\lambda_\alpha h)^m}{m!}
 {}\le(\mathrm e^{-\nu}\lambda_\alpha+\nu\Gamma)h-\nu(\Gamma h-m).
\end{equation}
Even if $m>\Gamma h$ in some intervals, the last term sums to $-\nu(\Gamma T-M)\le0$ for a common $\nu$. At $\beta=\alpha_{r'}$ (Appendix~\ref{app:max-order}), choose $\nu=\log(\lambda_\beta/d_\beta)$ to minimize the coefficient of $h$. Since $\mathrm e^{-\nu}\lambda_\beta=d_\beta$ and $\nu\Gamma=\nu d_\beta$, its minimum is $d_\beta(1+\nu)=C_\beta(\Gamma)$ by~\eqref{eq:calpha}. Using $r'-\nu\Gamma=d_\beta\theta_\beta$ from~\eqref{eq:tilted_information_limit} gives
\begin{equation}\label{eq:sp_dual}
 \sup_{0<\alpha\le1}\frac{1-\alpha}{\alpha}\bigl(\mathrm e^{-\nu}\lambda_\alpha+\nu\Gamma-r'\bigr)
 =\frac{1-\beta}{\beta}\bigl[C_\beta(\Gamma)-r'\bigr]=E_{\mathrm{sp}}^\Gamma(r').
\end{equation}
Factoring out $\mathrm e^{-\nu}$ gives the uncapped problem at rate $\lambda_\beta\theta_\beta$, with maximizer $\beta$ by Appendix~\ref{app:max-order}.

\emph{Step 2. Choosing the service rate.} Given $\mathcal F_{i-1}=\sigma(J,Y_{[0,(i-1)h]})$, the fixed policy determines the queue length at the start of interval $i$. By memorylessness, we can treat the packets present as an initial batch, including any packet in service. We use rate $v=\alpha\mu$ for both new and residual service, recovering the actual conditional law at $\alpha=1$. Thus~\eqref{eq:likelihood} and~\eqref{eq:martingale} apply conditionally on $\mathcal F_{i-1}$. Combining~\eqref{eq:sp_price} with $w_v$ and using $\log\alpha=-(1-\alpha)\theta_\alpha/\alpha$, we have
\begin{align}
 \log\frac{w_v h^m}{m!}+\nu(\Gamma h-m)&{}\le(\mathrm e^{-\nu}\lambda_\alpha+\nu\Gamma)h+\theta_\alpha m-vB\eqqcolon U_\alpha,\label{eq:sp_u}\\
 V_\alpha=\log\frac{w_v}{w_\mu}&{}=\frac{1-\alpha}{\alpha}\bigl[(\mathrm e^{-\nu}\lambda_\alpha+\nu\Gamma)h-U_\alpha\bigr].\label{eq:sp_v}
\end{align}
With $\Eb_v$ denoting conditional expectation at rate $v$,~\eqref{eq:martingale} gives
\begin{equation}\label{eq:sp_moments}
 \Eb_v m=v\Eb_v B,\qquad \Eb_v[(m-vB)^2]=\Eb_v m\le vh.
\end{equation}
We choose the rate to give $U_\alpha$ conditional mean $r'h$. By~\eqref{eq:sp_u} and~\eqref{eq:sp_moments},
\begin{equation}\label{eq:sp_root}
 \Eb_v U_\alpha=(\mathrm e^{-\nu}\lambda_\alpha+\nu\Gamma)h+(\theta_\alpha-1)\Eb_v m.
\end{equation}
Since $0<\theta_\alpha\le1$ and $\Eb_v m\le\alpha\mu h$, this mean tends to $\nu\Gamma h<r'h$ as $\alpha\downarrow0$. At $\alpha=1$ it is $(\mathrm e^{-\nu}\lambda_1+\nu\Gamma)h\ge Ch>r'h$ by the same minimization at order one. The mean is measurable in the history and continuous in $\alpha$ by dominated convergence ($m\le N_T$, $B\le h$). Bisection gives a measurable choice $\alpha_i\in(0,1)$.

Let $\widetilde{\mathsf P}$ and $\mathsf P$ denote the laws of $(J,Y)$ under the chosen rates and at $\mu$, respectively. With $U_i=U_{\alpha_i}$ and $V_i=V_{\alpha_i}$, the choice of $\alpha_i$ and~\eqref{eq:sp_dual}--\eqref{eq:sp_v} give
\begin{equation}\label{eq:sp_conditional}
  \widetilde{\Eb}[U_i\mid\mathcal F_{i-1}]=r'h,\qquad
 \widetilde{\Eb}[V_i\mid\mathcal F_{i-1}]\le h E_{\mathrm{sp}}^\Gamma(r').
\end{equation}
Since $(\theta_\alpha m-vB)^2\le(m-vB)^2+(vB)^2$,~\eqref{eq:sp_moments} bounds the conditional variance of $U_i$ by $\mu h+(\mu h)^2$. The terms $U_i-r'h$ are uncorrelated by~\eqref{eq:sp_conditional}, so Chebyshev's inequality gives, for $\varepsilon>0$,
\begin{equation}\label{eq:sp_sum}
 \widetilde{\mathsf P}\left\{\sum_{i=1}^k U_i>(r'+\varepsilon)T\right\}
 \le\frac{1}{\varepsilon^2}\left(\frac{\mu}{T}+\frac{\mu^2}{k}\right)\longrightarrow0.
\end{equation}

\emph{Step 3. Decoding in the auxiliary queue.} The law $Q$ assigns equal mass to at most $(N_T+1)^k$ count vectors. Multiplying the conditional densities of the ordered times over all intervals gives
\begin{equation}\label{eq:sp_counts}
 q(y)\ge (N_T+1)^{-k}\prod_{i=1}^k\frac{m_i!}{h^{m_i}}.
\end{equation}
In the product of the conditional densities, the log likelihood ratios add. Since $\sum_i\nu(\Gamma h-m_i)=\nu(\Gamma T-M)\ge0$,~\eqref{eq:sp_u} and~\eqref{eq:sp_counts} give
\begin{equation}\label{eq:sp_reference}
 \log\frac{\mathrm{d}\widetilde{\mathsf P}}{\mathrm{d}(P_J Q)}
 {}\le \sum_{i=1}^k U_i+k\log(N_T+1).
\end{equation}
Let $\widetilde P_{\mathrm e}$ be the auxiliary error probability. Under $P_JQ$ the decoder succeeds with probability $1/L_T$ since $J$ is uniform and independent of $Y$. Set $\varepsilon=(r-r')/4$. Outside the event in~\eqref{eq:sp_sum}, the right-hand side of~\eqref{eq:sp_reference} is at most $(r+r')T/2$ for all large $T$ since $k\log(N_T+1)=o(T)$. Changing measure on this set and applying~\eqref{eq:sp_sum} on its complement gives
\begin{equation}\label{eq:sp_uniform}
 1-\widetilde P_{\mathrm{e}}\le\eta_T\coloneqq
 \frac{1}{\varepsilon^2}\left(\frac{\mu}{T}+\frac{\mu^2}{k}\right)
 +\frac{\mathrm{e}^{(r+r')T/2}}{L_T}\longrightarrow0.
\end{equation}

\emph{Step 4. Returning to the actual queue.} Since $R_T\to r>(r+r')/2$,~\eqref{eq:sp_uniform} gives $\widetilde P_{\mathrm e}\to1$ uniformly over codes and seeds. Let $P_{\mathrm e}$ be the error probability at $\mu$. We apply data processing to the error indicator, whose entropy is at most $\log 2$. The chain rule and~\eqref{eq:sp_conditional} then give
\begin{equation}\label{eq:sp_kl}
 -\widetilde P_{\mathrm{e}}\log P_{\mathrm{e}}-\log 2
 \le\KL(\widetilde{\mathsf P}\Vert\mathsf P)
 =\sum_{i=1}^k\widetilde{\Eb}V_i
 \le T E_{\mathrm{sp}}^\Gamma(r').
\end{equation}
Since $\widetilde P_{\mathrm e}\ge1-\eta_T$, solving~\eqref{eq:sp_kl} for $P_{\mathrm e}$, averaging over the seeds, and taking the infimum over codes gives, for all sufficiently large $T$,
\begin{equation}\label{eq:sp_finite}
 P_{\mathrm{e}}^*\ge\exp\!\left\{-\frac{T E_{\mathrm{sp}}^\Gamma(r')+\log 2}{1-\eta_T}\right\}.
\end{equation}
Letting $T\to\infty$ and then $r'\uparrow r$ proves the bound by continuity of $E_{\mathrm{sp}}^\Gamma$ (Appendix~\ref{app:max-order}), including at $r=C$ where $\beta\uparrow1$.

\renewcommand{\baselinestretch}{1.15}\selectfont
\setlength{\abovedisplayskip}{5pt plus 1pt minus 2pt}\setlength{\belowdisplayskip}{5pt plus 1pt minus 2pt}

\filbreak
\section{Proof of the Gaussian Decoding Limit}\label{app:message-gaussian}
We prove~\eqref{eq:message_gaussian} of Theorem~\ref{thm:message_gaussian} for both classes of codes. Let $\kappa=\kappa_T$, $Q=Q_{\mu/\mathrm e,T,N_T}$, and $s_T=\Delta_T/\sqrt\kappa$. First suppose $s_T\to s\in\mathbb R$. Under the matching input, $Y\sim Q$, so $M/\kappa\to1$ in probability by Lemma~\ref{lem:resource_asymptotics}. An arbitrary feedback code may inject very few packets. We show that atypical counts contribute negligibly to its probability of correct decoding.

\emph{Step 1. Departure count on correct decoding.} Fix a feedback code and admissible seeds. Let $\pi_j$ and $\mathcal D_j$ denote the policy and decoding region for message $j$. Let $\mathcal D=\{\widehat J=J\}$ denote the correct decoding event and $S=M-\mu B_T^{\pi_J}(Y)$ the compensated departure count. By~\eqref{eq:row_score} and~\eqref{eq:uncapped_shannon_identity}, the likelihood ratio relative to $Q$ is $\mathrm e^{K_{1,T}+S}$ on feasible paths. Hence, for any measurable output set $\mathcal B$ and $u\in\mathbb R$, we have
\begin{align}
 \Pb\{\mathcal D,Y\in\mathcal B,S\le u\}
 &=\frac{1}{L_T}\sum_{j=1}^{L_T}
 \int_{\mathcal B\cap\mathcal D_j}\one\{S_\mu^{\pi_j}(y)\le u\}w_\mu^{\pi_j}(y)\,\xi(\mathrm{d}y)\notag\\
  &\le\mathrm{e}^{u-\Delta_T}Q(\mathcal B),
 \label{eq:gaussian_comparison}
\end{align}
where the last inequality follows from $\mathrm e^{K_{1,T}+S}/L_T\le\mathrm e^{u-\Delta_T}$ on $\{S\le u\}$ and $\sum_j Q(\mathcal B\cap\mathcal D_j)\le Q(\mathcal B)$ by disjointness. Now take $\mathcal B=\{|M-\kappa|>\eta\kappa\}$ with $0<\eta<1/2$. By~\eqref{eq:resource_count} in Lemma~\ref{lem:resource_asymptotics}, $Q(\mathcal B)\le\mathrm e^{-c_\eta\kappa}$ for large $\kappa$. For $u=\kappa^{3/4}$, $\mathrm e^{u-\Delta_T}Q(\mathcal B)\to0$ since $\Delta_T=O(\sqrt\kappa)$. By~\eqref{eq:martingale} and~\eqref{eq:uncapped_score_moments}, $\Eb S^2\le\min\{N_T,\mu T\}\le\mathrm e\kappa$, and Chebyshev's inequality gives $\Pb\{S>u\}\le\mathrm e/\sqrt\kappa$. Thus,~\eqref{eq:gaussian_comparison} yields
\begin{equation}\label{eq:gaussian_count}
 \Pb\{\mathcal D,|M-\kappa|>\eta\kappa\}
 \le\frac{\mathrm{e}}{\sqrt{\kappa}}+\mathrm{e}^{\kappa^{3/4}-\Delta_T}Q(\mathcal B)
 \longrightarrow0.
\end{equation}
This bound is uniform over feedback codes and admissible seeds.

\emph{Step 2. Replacing the random count by a fixed count.} Generate i.i.d.\ service times $X_i\sim\operatorname{Exp}(\mu)$ in advance, including those of unused packets, without revealing them to either terminal. Let $k=\lfloor\kappa\rfloor$ and define the centered partial sums $H_j=\sum_{i=1}^j(1-\mu X_i)$ with $H_0=0$. The busy time includes the first $M$ services and at most part of the next one. Hence $0\le B_T^{\pi_J}-\sum_{i=1}^M X_i\le X_{M+1}$, which gives
\begin{equation}\label{eq:score_sandwich}
 H_{M+1}-1\le S\le H_M.
\end{equation}
On the complementary event $\mathcal B^c=\{|M-\kappa|\le\eta\kappa\}$, both $M$ and $M+1$ lie within $d=\lceil\eta\kappa\rceil+2$ of $k$. By~\eqref{eq:score_sandwich}, $|S-H_k|\le1+\max_{|j-k|\le d}|H_j-H_k|$. This deterministic range avoids conditioning on $M$. For large $\kappa$, we have $k\ge d$. The increments of $H_j$ are independent with mean zero and variance one. Applying Kolmogorov's maximal inequality~\cite{Durrett2019} forward and backward from $k$ then gives
\begin{equation}\label{eq:message_clock_maximal}
 \Pb\left\{\max_{|j-k|\le d}|H_j-H_k|>\varepsilon\sqrt{\kappa}\right\}
 \le\frac{2d}{\varepsilon^2\kappa}.
\end{equation}
For any $\varepsilon>0$, we have $1\le\varepsilon\sqrt\kappa/2$ for all large $\kappa$. Combining~\eqref{eq:gaussian_count} with~\eqref{eq:message_clock_maximal} at $\varepsilon/2$ gives
\begin{equation}\label{eq:gaussian_local_upper}
 \limsup_{T\to\infty}\Pb\{\mathcal D,\,|S-H_k|>\varepsilon\sqrt{\kappa}\}
 \le\frac{8\eta}{\varepsilon^2}.
\end{equation}
Letting $\eta\downarrow0$ gives, for every $\varepsilon>0$,
\begin{equation}\label{eq:message_score_local}
 \Pb\{\mathcal D,\,|S-H_k|>\varepsilon\sqrt{\kappa}\}\longrightarrow0
\end{equation}
uniformly over feedback codes. For the matching input, $Q(\mathcal B)\to0$ directly, so the same argument gives~\eqref{eq:message_score_local} without $\mathcal D$.

\emph{Step 3. Matching the Gaussian bounds.} We allow a gap of $\kappa^{1/4}$ on either side of $\Delta_T$. This gap diverges and is negligible on the scale $\sqrt\kappa$. Taking $\mathcal B$ to be the whole output space and $u=\Delta_T-\kappa^{1/4}$ in~\eqref{eq:gaussian_comparison} gives $\Pb\{\mathcal D,S\le u\}\le\mathrm e^{-\kappa^{1/4}}$. For $S>u$,~\eqref{eq:message_score_local} gives
\begin{equation}\label{eq:message_gaussian_finite_converse}
 P_{\mathrm c}\le\Pb\!\left\{\frac{H_k}{\sqrt{\kappa}}>s_T-\kappa^{-1/4}-\varepsilon\right\}+o(1).
\end{equation}
By the central limit theorem and $k/\kappa\to1$, $H_k/\sqrt\kappa$ converges in distribution to a standard normal random variable. Since the remainder in~\eqref{eq:message_gaussian_finite_converse} is uniform, we can average over the seeds and take the supremum over codes to obtain $\limsup_{T\to\infty}P_{\mathrm c,\mathrm{fb}}^*\le\Phi(\varepsilon-s)$. Letting $\varepsilon\downarrow0$ yields the converse bound $\Phi(-s)$.

For achievability without feedback, take $v=\mu$ and $\lambda=\mu/\mathrm e$. By Step~2, $S/\sqrt\kappa$ has the same normal limit under the matching input. Since $I_{\mu,\mu/\mathrm e}=K_{1,T}+S$ and $Z_\mu=0$, Lemma~\ref{lem:matched_task_code} with $t=0$ and $\gamma=\kappa^{1/4}$ gives
\begin{equation}\label{eq:message_gaussian_finite_lower}
 P_{\mathrm c,\mathrm{nf}}^*\ge
 \Pb_{\mu,\mu/\mathrm{e}}\!\left\{\frac{S}{\sqrt{\kappa}}>s_T+\kappa^{-1/4}\right\}
 -\mathrm{e}^{-\kappa^{1/4}}\longrightarrow\Phi(-s).
\end{equation}
Since $P_{\mathrm c,\mathrm{nf}}^*\le P_{\mathrm c,\mathrm{fb}}^*$, both probabilities converge to $\Phi(-s)$.

\emph{Step 4. Arbitrary message counts.} If $s_T\to-\infty$, Corollary~\ref{lem:sparse_interface} with $\Delta=-\Delta_T$ gives $P_{\mathrm c}^*\to1$. If $s_T\to\infty$, take $u=\Delta_T/2$ in~\eqref{eq:gaussian_comparison} and use Chebyshev's inequality for $S>u$. Then $P_{\mathrm c}^*\le\mathrm e^{-\Delta_T/2}+4\mathrm e/s_T^2\to0$. Every subsequence has a further subsequence along which $s_T$ converges in $[-\infty,\infty]$ and $P_{\mathrm c}^*-\Phi(-s_T)\to0$, which proves~\eqref{eq:message_gaussian}.

\endgroup

\section*{Acknowledgments}\addcontentsline{toc}{section}{Acknowledgments}
\noindent\emph{Generative AI use disclosure.} The authors used OpenAI Codex (GPT-6.2 Astra, Ultra mode) during the development and preparation of this manuscript. The system assisted in formulating and refining intermediate lemmas, checking algebraic and probabilistic calculations, identifying possible logical gaps, and editing the exposition. The authors independently verified the mathematical statements, proofs, and references and take full responsibility for the contents of the manuscript.

\begingroup
\renewcommand{\bibsection}{\section*{\refname}\addcontentsline{toc}{section}{\refname}}
\interlinepenalty=10000
\renewcommand{\baselinestretch}{1.05}\selectfont

\bibliographystyle{plain}
\bibliography{references}
\endgroup
\end{document}